\documentclass[aip,pop,reprint,amsmath,amssymb,floatfix]{revtex4-2}
\usepackage{graphicx}
\graphicspath{{figures/}}
\usepackage{array}
\usepackage{bm}
\usepackage[hidelinks,hypertexnames=false]{hyperref}

\begin{document}

\title{{Experimental investigation of magnetic-field-dependent edge-to-core
heating and transport in Proto-Lite}}

\author{Atul Kumar}
\email{kumara@ornl.gov}
\affiliation{Oak Ridge National Laboratory, Oak Ridge, Tennessee 37831, USA}
\author{Wouter Tierens}
\affiliation{Oak Ridge National Laboratory, Oak Ridge, Tennessee 37831, USA}
\author{John Caughman}
\affiliation{Oak Ridge National Laboratory, Oak Ridge, Tennessee 37831, USA}
\author{Gayatri Dhamale}
\affiliation{Oak Ridge National Laboratory, Oak Ridge, Tennessee 37831, USA}
\author{Joshua Larson}
\affiliation{Oak Ridge National Laboratory, Oak Ridge, Tennessee 37831, USA}
\author{Seungsup Lee}
\affiliation{Oak Ridge National Laboratory, Oak Ridge, Tennessee 37831, USA}
\author{Theodore Biewer}
\affiliation{Oak Ridge National Laboratory, Oak Ridge, Tennessee 37831, USA}
\author{Jake Nichols}
\affiliation{Oak Ridge National Laboratory, Oak Ridge, Tennessee 37831, USA}
\author{Gary Staebler}
\affiliation{Oak Ridge National Laboratory, Oak Ridge, Tennessee 37831, USA}
\author{Ezekial Unterberg}
\affiliation{Oak Ridge National Laboratory, Oak Ridge, Tennessee 37831, USA}

\date{December 8, 2026}

\begin{abstract}
{Proto-Lite is a linear helicon device whose plasma flows toward an
upstream dump and a downstream target. Infrared thermography of the two
end plates and, partially, the helicon window measures surface heat
loading as the source magnetic field changes, while double Langmuir probes
and field-line mapping characterize the incident plasma. Raising the field
from 32.8 to 52.8~mT increases the target electron density from
$0.8\times10^{19}$ to $5.1\times10^{19}$~m$^{-3}$ and produces strong
central target heating, while the dump remains edge dominated. The dominant
dump heat lobes lie near the last uninterrupted flux surface and differ from
the projected window hot spots at the dump, consistent with plasma-borne heating
associated with helicon coupling. At low and high field, the dump regions
receive about 0.43 and 1.1~kW and the target 0.05 and 0.25~kW. The observed
window region, about one quarter of its surface, receives an estimated 11
and 8~kW, so the measured regions account for about 12\% and 9\% of the
forward RF power. The window heat load on low-$\psi_N$ surfaces
is spatial evidence for thermal-sheath-driven heating, with a secondary
RF-sheath contribution near the antenna helix. A reduced field-line model
captures the high-field central target load but not the edge structure. For
MPEX, complementary dump, target, and window measurements, broader
diagnostic coverage, and high-fidelity models are needed to separate source
heating, downstream delivery, and local plasma-facing component heating.}
\end{abstract}

\maketitle

\section{Introduction}
\label{sec:introduction}

High-power helicon sources efficiently generate dense plasmas for plasma
processing, electric propulsion, and plasma--material interaction studies
\cite{Chen:1997,Arnush:1998,Kline:2002,Charles:2008,Santoso:2015,Thakur:2021}.
The Material Plasma Exposure eXperiment (MPEX) uses this capability to produce
long-pulse, fusion-relevant plasmas for testing plasma-facing materials
\cite{rapp2020,Lau_2023,Rapp:2023,kumar:2023}. In this application, source performance is
set not only by the total coupled RF power, but also by where that power is
absorbed, how efficiently it produces a dense plasma, and how the resulting
particle and energy fluxes are distributed among plasma-facing surfaces.
Localized edge absorption can increase source-region heat loading without
producing the central downstream plasma required for controlled material
exposure. Conversely, efficient core coupling must still be assessed together
with losses to the source window, limiter, upstream dump, and downstream
target.

The applied magnetic field is a primary control parameter for helicon-wave
propagation, mode structure, accessibility, and plasma production. Changing
the field modifies the wave dispersion and radial mode structure while also
changing the flux-tube expansion and the connection of the plasma to material
boundaries. Proto-MPEX experiments identified a magnetic-field-dependent
transition from edge-dominated coupling to a dense helicon regime with
enhanced core power deposition \cite{Piotrowicz:2018:PoP,Piotrowicz:2018a}.
Infrared (IR) thermography of the Proto-MPEX target showed that the
balance between edge and core heat flux depends on the helicon power and
magnetic field, and that the central heat flux follows the Langmuir-probe
density \cite{Lau:2020}. IR images of the helicon window further showed
that the position and magnitude of localized surface heating depend
strongly on magnetic configuration \cite{Caneses:2021}.

{Proto-Lite\cite{Larson2026MPEXResearchPlan,Biewer:2026} retains the
principal helicon-source geometry and magnetic-field control relevant to
Proto-MPEX. Plasma produced within the antenna-surrounded dielectric window
flows toward an upstream dump and, through a radius-defining limiter, toward
a downstream target (Section~\ref{sec:geometry}). These upstream/downstream
labels denote device orientation; plasma flows away from the source toward
both ends. Diagnostic access to the two end plates and, partially, the window permits
comparison of their spatial heat-load patterns.}

{This work investigates magnetic-field-dependent surface loading in
Proto-Lite using IR thermography of the target and dump end plates and,
partially, the helicon window. Double Langmuir probe (DLP) measurements of
the plasma density and temperature provide the plasma conditions used to
interpret the IR heat loads. We examine the
emergence of central target heating at higher density and field, the
persistent edge-dominated heating at the dump, and the correspondence of window
hot spots with magnetic geometry and possible thermal- and RF-sheath
contributions. {The comparison distinguishes plasma-borne heat flux
from direct magnetic connection to a window hot spot, and tests how
downstream interception changes the heating signature reaching the target.} Integrated heat loads quantify power sharing within the
observed regions, providing partial accounting rather than a closed
power balance.}

{A magnetic-field scan of electron density $n_e$ and temperature $T_e$
provides context for the IR observations and DLP-derived Bohm
thermal-sheath estimates. Axisymmetric field-line tracing projects the
observed window sector onto the dump and defines a loss-free reference
for mapping dump heat flux to the target. Two-dimensional maps and
selected lineouts assess agreement in footprint and magnitude, while
an independent dump-side DLP profile tests magnetic-compression scaling.
The reduced magnetic field-line tracing neglects any volumetric energy exchange, cross-field
transport, and changes in sheath conditions, limiting its interpretation
particularly near the plasma edge. {Quantitative interpretation of
window heat loading requires coupled RF absorption, plasma--neutral transport,
plasma--sheath interactions, and the material response. A high-fidelity
treatment using the iterative COMSOL--HERMES RF--plasma transport
framework \cite{Kumar2026ProtoMPEX}, together with appropriate sheath and
material-response models, will be reported separately.}}

{Sections~\ref{sec:geometry} and~\ref{sec:experiment} describe the device
and diagnostic processing. Section~\ref{sec:results} presents the
measurements and power accounting, Section~\ref{sec:reduced} introduces
the reduced model, and Section~\ref{sec:discussion} provides the discussion and conclusions.}

\section{Proto-Lite geometry and magnetic configuration}
\label{sec:geometry}

Proto-Lite\cite{Larson2026MPEXResearchPlan,Biewer:2026} is a linear helicon plasma device at Oak Ridge National Laboratory.
A 13.56~MHz water-cooled double-helix half-turn antenna surrounds a 30-cm-long
cylindrical silicon nitride (Si$_3$N$_4$) dielectric window
\cite{Larson2026MPEXResearchPlan}. The plasma-facing window surface is
coated with plasma-sprayed tantalum pentoxide (Ta$_2$O$_5$) to reduce RF-sheath-induced erosion and
impurity release \cite{Dhamale:2024}. Eight water-cooled solenoids produce a
converging source field and an approximately uniform downstream transport
field. The solenoids are controlled by three power supplies: PS1 drives coils 1 and 5--8, {TR1 drives coils 3--4 beneath the helicon source, and TR2 drives coil 2.} A cylindrical stainless-steel limiter defines the transmitted plasma radius between
the source region and the downstream target. An upstream dump intercepts
plasma on the opposite side of the source.

\begin{figure*}[!tp]
\centering
\includegraphics[width=0.97\linewidth]{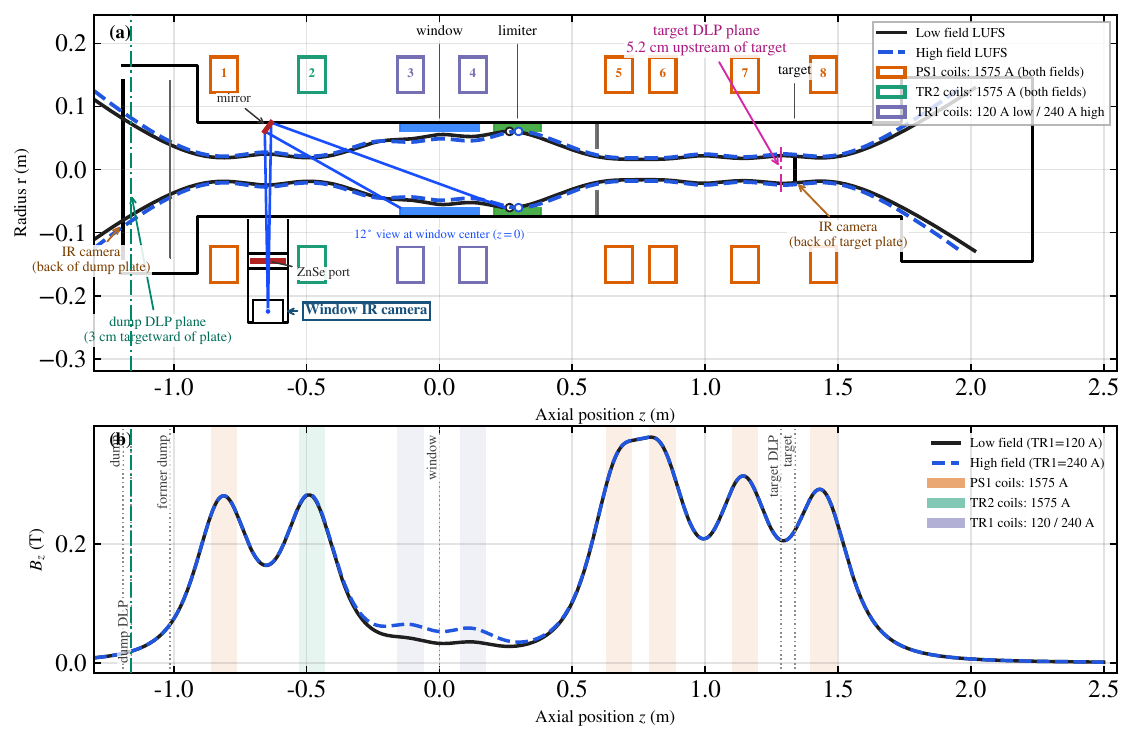}
\caption{{Proto-Lite geometry with the helicon window centered at
$z=0$. The former and relocated dump positions are approximately
$z=-1.01$ and $-1.19$~m; the dump DLP plane is at $z=-1.16$~m.
The upper panel marks the target DLP plane 5.2~cm upstream of the target
and the limiter-defined last uninterrupted flux surfaces (LUFS) at low
field ({TR1}=120~A) and high field ({TR1}=240~A). The lower panel compares
the on-axis magnetic fields.}}
\label{fig:dumpgeom}
\end{figure*}

Figure~\ref{fig:dumpgeom} overlays the low- and high-field magnetic geometries
used to locate the upstream dump, helicon window, limiter, target DLP, and
target. The axial coordinate is defined so that the
window center is at $z=0$~m. The target DLP
is located 5.2~cm upstream of the target plate.
Separate IR cameras
observe the rear surfaces of the thin stainless-steel target and dump
plates (Section~\ref{sec:ir_method}). A mirror-based
optical path views the inner surface of the plasma-facing
helicon window, following the general arrangement used for Proto-MPEX
\cite{Caneses:2021}, where one such view covered about 150$^\circ$ of the window. The window view is centered on the mid-window generator
{{$(\theta,z)=(0^\circ,0)$, with $z$ measured from the window center}
(the azimuth is defined in Section~\ref{sec:window_method})} and is oblique to the device axis by
approximately 12$^\circ$, similar to the Proto-MPEX optical
arrangement. {{The nominal view spans the side of the window from
$270^\circ$ through $0^\circ$ to $90^\circ$, with the antenna top at
$90^\circ$.} The full
antenna circumference is retained in Fig.~\ref{fig:window} to show these
connections and the {part of the helix that lies in} the viewed sector; the coordinate and
registration conventions are specified in Section~\ref{sec:window_method}.}

{The dump plate was at its former position, $z=-1.0137$~m, for the
IR heat-load measurements (shots 1002391 and 1002392) and for the
window-to-dump projection. Only the independent high-field dump-DLP
comparison (shots 1002771--1002788, Section~\ref{sec:density_transport})
uses the relocated plate: it was moved 7.00~in (17.78~cm) upstream to
$z=-1.1915$~m, and the dump-side DLP sampling plane is at $z=-1.1615$~m,
3.00~cm targetward of the moved plate. Figure~\ref{fig:dumpgeom} marks both
plate positions, the DLP planes, and the limiter-defined flux boundaries.
Each analysis uses the field-line mapping for its own plate position.}

The detailed target--dump comparison uses shots 1002391 and 1002392,
whose principal operating parameters are listed in
Table~\ref{tab:operating}. {The window measurements use low-field
shot 1002875 and high-field shot 1002791 from a separate campaign.
These are paired with shots 1002391 and 1002392, respectively, by
magnetic-field setting and nominal forward RF power, and are treated
as representative of the same two operating conditions. The resulting
power accounting covers the observed surface regions and does not
constitute a simultaneous, whole-device power balance.}

\begin{table}[!htbp]
\caption{Representative operating conditions for the target/dump comparison.}
\label{tab:operating}
\begin{ruledtabular}
\begin{tabular}{lcc}
Parameter & Low field & High field\\
\hline
Shot & 1002391 & 1002392\\
Working gas & D$_2$ & D$_2$\\
RF frequency (MHz) & 13.56 & 13.56\\
Forward RF power (kW) & {$\sim95$} & $\sim95$\\
{$B_z$ at window center, $z=0$ (T)} & {0.0328} & 0.0528\\
$n_e$ at target ($10^{19}$~m$^{-3}$) & 0.84 & 5.14\\
$T_e$ at target (eV) & 1.14 & 2.36\\
{Nominal RF pulse length (s)} & {0.5} & {0.5}\\
\end{tabular}
\end{ruledtabular}
\end{table}

\section{Experimental data and diagnostic processing}
\label{sec:experiment}

\subsection{Target and dump infrared thermography}
\label{sec:ir_method}

The target and dump are viewed from the rear by radiometric FLIR infrared
cameras through ZnSe viewports; the cameras typically record at 50~fps
\cite{Larson2026MPEXResearchPlan}. {Fiducial features on each plate set the
image scale and plate center. {A 25.4-mm square fiducial gives
2.48~pixels~mm$^{-1}$ at the target; orthogonal dump fiducials give
3.63 and 3.64~pixels~mm$^{-1}$.}} During the initial
temperature rise, each plate is treated as a lumped thermal mass, following
the procedure used for Proto-MPEX and Proto-Lite plate thermography
\cite{Showers:2016,Larson2026MPEXResearchPlan}. {This assumes that (i) the
plate is thin, so its temperature is uniform across the thickness $h$ and the
camera, which views the rear surface, measures the plate temperature; (ii) the
absorbed heat is stored in the plate, i.e., conduction within the plane,
radiation, and conduction to the supports are neglected during the
initial temperature rise (of order 10--70~K);
and (iii) $\rho$ and $c_p$ are constant.} {The positive net surface heat flux is}
then estimated as
\begin{equation}
q_{\rm IR}(x,y,t)=
\max\left[\rho c_p h\frac{\partial T(x,y,t)}{\partial t},0\right],
\label{eq:qir}
\end{equation}
where $\rho=7894$~kg~m$^{-3}$ and $c_p=530$~J~kg$^{-1}$~K$^{-1}$ are the
density and specific heat of 304 stainless steel, and $h$ is the plate
thickness. The target and dump thicknesses are 1.52 and 0.76~mm,
respectively. The reported maps are averages over frames 2--4 of the
exported radiometric temperature arrays, whose median frame intervals are
0.112~s at the target and 0.113~s at the dump. Negative values of
$\partial T/\partial t$ are excluded. Power is obtained by integrating the
registered heat flux over the physical pixel area.

{These assumptions are least restrictive early in the heating, when lateral
conduction and radiative losses are smallest. The through-thickness gradient
affects the earliest rear-surface slopes. The characteristic
through-thickness time $h^2/(\pi^2\alpha)$, with $\alpha=k/(\rho c_p)$ the thermal diffusivity, is about 0.06~s for the
target and 0.015~s for the dump (304 stainless steel,
$k\approx16$~W~m$^{-1}$~K$^{-1}$); several such times are needed for
settling. The finite plate response therefore contributes uncertainty
to the early-frame heat-flux estimates.}

\subsection{Helicon-window thermography}
\label{sec:window_method}

\paragraph*{Geometry and registration.}
{The window is described by $(R_{\rm w},\theta,z)$ in the right-handed
device frame, with $(x,y)=(R_{\rm w}\cos\theta,R_{\rm w}\sin\theta)$;
increasing $\theta$ is counterclockwise viewed from the target looking
upstream. The nominal camera view spans $270^\circ$ through $0^\circ$ to
$90^\circ$, shown as $-90^\circ$ to $90^\circ$ on signed-angle plots, and
the antenna top is at $+90^\circ$. The axial coordinate $z=0$ is the fixed
antenna/model reference, and $+z$ points toward the limiter and target. The
IR data are registered 2~cm toward the dump, placing the measured cylinder
center at $z=-2$~cm; the inner projected rim is toward the limiter
($z=+13$~cm), and the outer rim is toward the dump ($z=-17$~cm). This
convention applies to the window comparisons (Figs.~\ref{fig:window},
\ref{fig:windowprofile}, \ref{fig:window_to_dump}, and
\ref{fig:window_dump_connection}) and the RF-route appendix; the device
schematic in Fig.~\ref{fig:dumpgeom} retains its stated hardware coordinate.

The reconstruction follows the homographic method of Proto-MPEX
\cite{Caneses:2021}. There, a camera viewed the inner window surface through a
mirror at approximately $12^\circ$ to the device axis, and a pin-hole camera model
projected a cylindrical grid of known window diameter and length onto the image plane,
which was then mapped back to $(z,\theta)$ through conjugate points. Here the same
projection is used, but the camera pose and an effective focal length are fitted
simultaneously to the two circular rims of a cylinder with plasma-facing radius $R_{\rm w}={0.0602}$~m
({the 6.0325-cm inner radius of the silicon nitride (Si$_3$N$_4$) window
less the 0.1-mm tantalum pentoxide (Ta$_2$O$_5$) coating})) and
length 0.30~m by robust nonlinear least squares. The fitted viewing direction meets the window surface at ${11.7}^\circ$ at the
window center (${8.3}$--${12.3}^\circ$ over the registered sector), consistent with the
Proto-MPEX arrangement. 

A regular $(z,\theta)$ grid is projected into the camera image, and the
original temperatures are sampled by bilinear interpolation. Both shots
use the same camera and mask. All registered measurements are retained;
locations outside the image, occluded by the cylinder, or lacking valid
temperature histories are masked. No heat flux is extrapolated into
unmeasured areas.

The oblique view makes the result sensitive to directional emissivity.
Surface integrals use the cylindrical area element
$R_{\rm w}\,dz\,d\theta$, rather than image-plane pixel area.}

\paragraph*{Thermal model and uncertainties.}
{The heat flux is recovered {pixel by pixel} from the measured surface temperature
by regularized inversion of one-dimensional transient conduction through the
Ta$_2$O$_5$ coating {(assumed $k=0.65$~W~m$^{-1}$~K$^{-1}$, within 0.3--1)} and the {6.35-mm} Si$_3$N$_4$
wall, with a perfectly bonded interface, an adiabatic outer surface, and
second-difference regularization; the model, the heating-onset timing, and the
sensitivity to the thermal diffusion time are given in
Appendix~\ref{app:window_model} (Fig.~\ref{fig:windowdiffusion}).
{The coating conductivity is the dominant uncertainty: over
$k=0.3$--1~W~m$^{-1}$~K$^{-1}$ the inferred window power ranges from
0.57 to 1.27 times its nominal ($k=0.65$) value
(Appendix~\ref{app:window_uncert}).
Unmodeled contact resistance would lower the inferred flux further,} whereas an overestimated
emissivity can bias it downward.  The window fluxes
and the power accounting that uses them are therefore model-dependent
estimates, and the spatial pattern is more robust than the absolute magnitude.}

\paragraph*{Window maps and integrated quantities.}
{The maps average frames 15--18, approximately 0.50--0.60~s in both
shots; frame 19 straddles heating turn-off and is excluded. Negative
reconstructed mean fluxes are set to zero for the maps and integrals.} The color maps in Fig.~\ref{fig:window} share one
absolute scale; the per-shot heat-flux contours drawn on them are levels of
each map normalized independently to its own maximum,
\begin{equation}
 \widehat q_{\rm IR}(\theta,z)=
 \frac{\max[\overline q_{15:18}(\theta,z),0]}
 {\max_{\theta,z}\{\max[\overline q_{15:18}(\theta,z),0]\}},
 \label{eq:window_norm}
\end{equation}
so that the shape of each footprint can be compared independently of its
amplitude. {For display, the black contours in Fig.~\ref{fig:window}
instead use a mask-weighted Gaussian-smoothed map normalized to its own
maximum. This display smoothing preserves the missing-data mask; the
color maps and power integrals use the unsmoothed reconstructed heat flux.} The heating rate over the observed sector is
\begin{equation}
 P_{\rm obs}=
 \sum_{(z,\theta)\in\mathcal M}
 \overline q_{15:18}(z,\theta)\,R_{\rm w}\Delta z\,\Delta\theta ,
 \label{eq:window_power}
\end{equation}
where $\mathcal M$ is the projected-camera mask and $\Delta\theta$ is in
radians. This is the discrete form of the window heating rate
$\dot Q=\int\!\!\int q\,R_{\rm w}\,dz\,d\theta$ used for Proto-MPEX
\cite{Caneses:2021}. {Here $\dot Q$ is the total heating rate of the observed
window (W).} The azimuthally integrated line heat load  is the same quantity integrated around the
observed azimuth at each axial position, {i.e., the power per unit axial
length (W~m$^{-1}$); it separates the axial dependence from the azimuthal
structure of the antenna straps,}
\begin{equation}
 \frac{d\dot Q}{dz}(z)=R_{\rm w}\int_{\Theta_{\rm valid}(z)}
 \overline q_{15:18}(z,\theta)\,d\theta ,
 \label{eq:window_lineload}
\end{equation}
with the integration restricted to valid camera {pixels}.
{The mask covers about one quarter of the window surface. Power is
reported only for that observed region.} 

\paragraph*{RF sheath-voltage reference.}
{The white contours in Fig.~\ref{fig:window} are calculated from the COMSOL electromagnetic solution. The plotted quantity is
the estimated local RF voltage amplitude across the modeled radial
sheath,
\begin{equation}
 V_{\rm sh,RF}(\theta,z)\simeq\delta_s|\widetilde E_r|,
 \qquad
 \widetilde E_r=\frac{x\widetilde E_x+y\widetilde E_y}
 {\sqrt{x^2+y^2}},
 \label{eq:rf_window_estimate}
\end{equation}
where $\delta_s$ is the modeled sheath thickness and tildes denote complex
RF fields. Appendix~\ref{app:rf_footprint} describes a profile beneath the projected
antenna and a direct check against the saved finite-element solution.}

\subsection{{Double Langmuir probes, probe shadow, and sheath heat flux}}
\label{sec:dlp_method}

The target DLP is scanned along a $-45^\circ$ chord 5.2~cm upstream of the
target using a manual radial drive \cite{Larson2026MPEXResearchPlan}. It is
moved between shots, so radial profiles are assembled from repeat
discharges.

{The independent dump-side DLP profile used in
Section~\ref{sec:density_transport} is sampled along a horizontal chord,
whereas the target DLP scans along the $-45^\circ$ chord. The two probes
therefore sample different azimuthal sections of the plasma.}

{The DLP sampling chord and probe footprint are registered against
the target IR maps. The footprint is identified from its IR shadow in
reference shot 1002379 (Appendix~\ref{app:dlp_shadow},
Figs.~\ref{fig:dlp_path} and~\ref{fig:shadow}). The dominant edge-peaked  heat
lobes lie outside the registered shadow mask.}

The measured $n_e$ and $T_e$ are averaged over the high-power
phase of the discharge and are taken as representative of the target
conditions, an assumption that is primarily valid at low recycling. They are
converted to a thermal-sheath heat-flux estimate,
\begin{equation}
q_{\rm sh}=\gamma_{\rm sh} n_e eT_e c_s,
\qquad
c_s=\left[\frac{eT_e(1+T_i/T_e)}{m_i}\right]^{1/2},
\label{eq:sheath}
\end{equation}
with deuterium ion mass and $T_i=T_e$. Thus
$q_{\rm sh}\propto n_eT_e^{3/2}$. A least-squares comparison with the IR profile gives
$\gamma_{\rm eff}=1.09$ for the present normalization, and this value is
used for every $q_{\rm sh}$ quoted below. It is well below the classical
Bohm-sheath transmission coefficient ($\gamma_{\rm sh}\approx7$ for
$T_i=T_e$ deuterium\cite{Stangeby2000}); the fitted value includes probe, mapping, and
spatial-averaging effects and is not interpreted as a universal sheath
transmission coefficient. 

{The DLP values and error bars are the mean and standard deviation of
the samples in a 100-ms window ending 50 ms before the end of each record,
0.3--0.4~s after the density rise. This window lies on the density plateau
and is comparable to, though not synchronized with, the IR averaging
intervals (frames 15--18, about 0.50--0.60~s).} Assuming independent $n_e$ and $T_e$ errors, the propagated fractional
uncertainty in the sheath estimate is
\begin{equation}
\left(\frac{\sigma_q}{q}\right)^2=
\left(\frac{\sigma_n}{n_e}\right)^2+
\frac{9}{4}\left(\frac{\sigma_T}{T_e}\right)^2.
\label{eq:sigma_q}
\end{equation}
Additional systematic uncertainty arises from the probe area, magnetic
registration, and the assumptions $T_i=T_e$ and constant $\gamma_{\rm sh}$.

\subsection{{Magnetic mapping and particle-flux reference}}
\label{sec:mapping_method}
{The axisymmetric magnetic field is labeled by the magnetic flux
\begin{equation}
\psi(r,z)=2\pi\int_0^r B_z(r',z)\,r'\,dr'.
\label{eq:psi_def}
\end{equation}
Equal flux, $\psi(r_1,z_1)=\psi(r_2,z_2)$, selects corresponding radii
at the diagnostic planes. We use the shot-specific magnetic fields for
shots 1002391 and 1002392. The LUFS is
the outermost surface that clears the limiter, with
$\psi_N=\psi/\psi_{\rm LUFS}=1$ on this surface.}

{Magnetic mapping specifies geometric correspondence, whereas particle
conservation also includes transport across flux surfaces. In steady state\cite{kumar:2023, kumar:2024},
\begin{equation}
B\frac{\partial}{\partial s}\left(\frac{n_eu_\parallel}{B}\right)
=S_{\rm net}-\nabla\cdot\boldsymbol{\Gamma}_\perp,
\label{eq:particle_continuity}
\end{equation}
where $s$ is distance along the field, $u_\parallel$ is the parallel
velocity, $B$ is the field magnitude, $S_{\rm net}$ is the net volumetric
particle source, and $\boldsymbol{\Gamma}_\perp$ is the perpendicular
particle flux. For steady flow in the absence of volumetric particle
sources and sinks, and with weak cross-field particle exchange,
$n_eu_\parallel/B$ is approximately constant along a flux tube.}

{We express parallel flow through the outgoing Mach number
$M_j=|u_{\parallel,j}|/c_{s,j}$, where $j=d,t$ denotes the dump or target
probe plane and $c_s$ is defined in Eq.~(\ref{eq:sheath}). Assuming equal
outgoing particle flux per unit magnetic flux gives the mapped density
\begin{equation}
\begin{array}{c}
n_{e,t}^{\rm ref}(r_t)=n_{e,d}(r_d)
\displaystyle\frac{B_t(r_t)}{B_d(r_d)}
\frac{M_d(r_d)c_{s,d}(r_d)}{M_t(r_t)c_{s,t}(r_t)},\\[3pt]
\psi(r_t,z_t)=\psi(r_d,z_d).
\end{array}
\label{eq:ne_compression}
\end{equation}
The plotted dump-to-target DLP reference assumes $M_d=M_t=1$, deuterium
ions, and $T_i=T_e$. The magnetic-field ratio accounts for compression;
the sound-speed ratio retains the measured temperature dependence even
when the Mach numbers are equal. Neither probe-plane Mach number is
measured here. The helicon source feeds opposing exhausts, so equal
outgoing flux per unit magnetic flux is an additional assumption,
rather than a consequence of continuity along either branch.}

\section{Experimental results}
\label{sec:results}

\subsection{Magnetic-field scan and helicon operating regime}
\label{sec:bscan}

\begin{figure*}[!tp]
\centering
\includegraphics[width=0.7\linewidth]{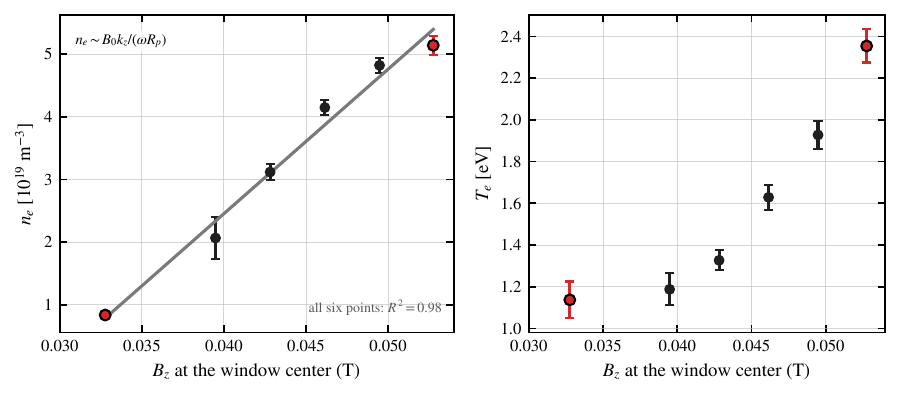}
\caption{(a) Electron density and (b) electron temperature at the target
versus magnetic field at the window center, computed from the current in
coils 3--4 (TR1). Black symbols show the field scan at TR1 = 160, 180, 200
and 220~A; red symbols show the representative low- and high-field
conditions at TR1 = 120 and 240~A, which replace the scan points at the
lowest and highest settings. The gray line in (a) is an ordinary
least-squares fit to all six plotted density means. Error bars give the
standard deviation of the samples in the 100-ms averaging interval, which
ends 50 ms before the end of each record.}
\label{fig:bscan}
\end{figure*}

Figure~\ref{fig:bscan} shows target-DLP measurements over a source-field
range of {32.8}--{52.8}~mT, evaluated at the window center ($z=0$).
At the representative low- and high-field settings of {32.8} and
52.8~mT, $(n_e,T_e)$ increases from
$(0.84\times10^{19}\,\mathrm{m}^{-3},1.14\,\mathrm{eV})$ to
$(5.14\times10^{19}\,\mathrm{m}^{-3},2.36\,\mathrm{eV})$.
{Density rises approximately linearly with field ($R^2=0.98$ for a linear
fit to the six plotted points), whereas $T_e$ rises more steeply at the
highest fields.}

The density increase is qualitatively consistent with helicon fast-wave
normal-mode scaling,
$n_e\propto B_0k_z/(\omega R_p)$ \cite{Piotrowicz:2018a},
where $B_0$ is the source field, $k_z$ the axial wavenumber,
$\omega=2\pi\times13.56$~MHz the drive angular frequency, and $R_p$
the plasma radius. For fixed $k_z$, $\omega$, and $R_p$, this scaling
predicts $n_e\propto B_0$, consistent with the
scan.
Together with the higher $T_e$, these observations support a dense
helicon regime at higher field, although the contributions of RF
coupling, ionization, and confinement are not separately resolved.

\subsection{Target and dump heat loading}
\label{sec:plate_results}

\begin{figure}[!htbp]
\centering
\includegraphics[width=\linewidth]{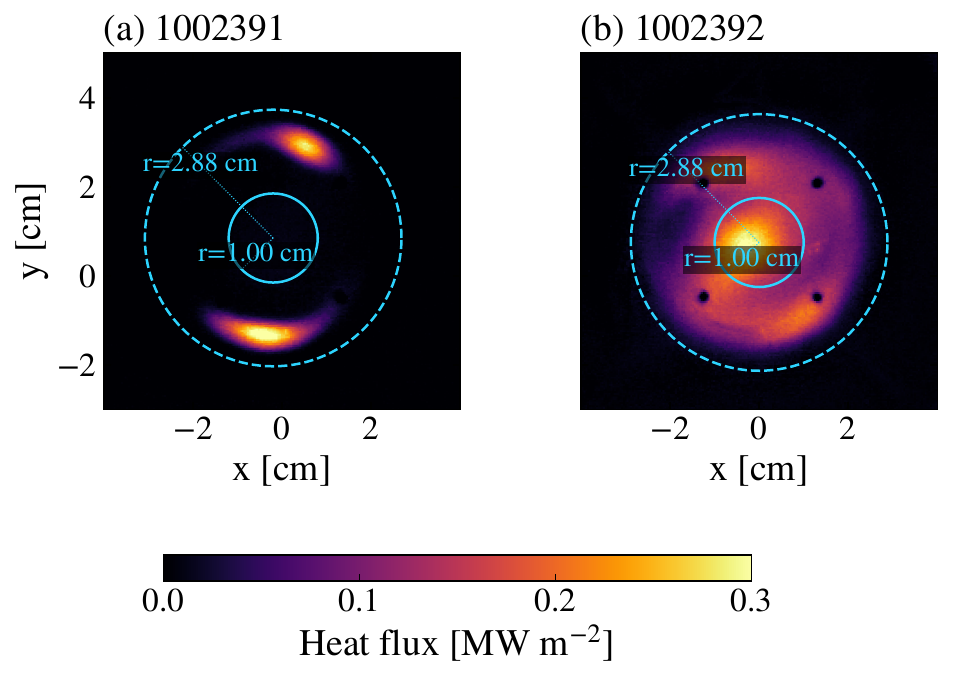}
\caption{{Registered target heat flux for (a) low-field shot 1002391
and (b) high-field shot 1002392, averaged over frames 2--4 on a common
linear scale. The solid ($r=1.00$~cm) and dashed ($r=2.88$~cm) circles bound
the central-disk and annulus integration regions in Table~\ref{tab:power}; the
limiter-defined plasma radius at the target is 2.26~cm at low field and
2.44~cm at high field.
Both end plates are shown in the target-camera orientation, viewed from downstream.}}
\label{fig:target}
\end{figure}

The target heat-flux maps in Fig.~\ref{fig:target} change qualitatively with magnetic field. The low-field map (shot 1002391) is dominated by two edge-peaked heat lobes with no resolved central heating, whereas the high-field map (shot 1002392) develops broad central heating while retaining edge heating structure. This transition accompanies the increase in $n_e$ and $T_e$ in Fig.~\ref{fig:bscan}. The Bohm-sheath scaling, $q_{\rm sh}\propto n_eT_e^{3/2}$, predicts stronger target heating in the denser, hotter plasma; this comparison is examined quantitatively in Section~\ref{sec:sheath_results}. The measured pattern shows a redistribution toward the center rather than a uniform increase across the plate.

\begin{figure}[!htbp]
\centering
\includegraphics[width=\linewidth]{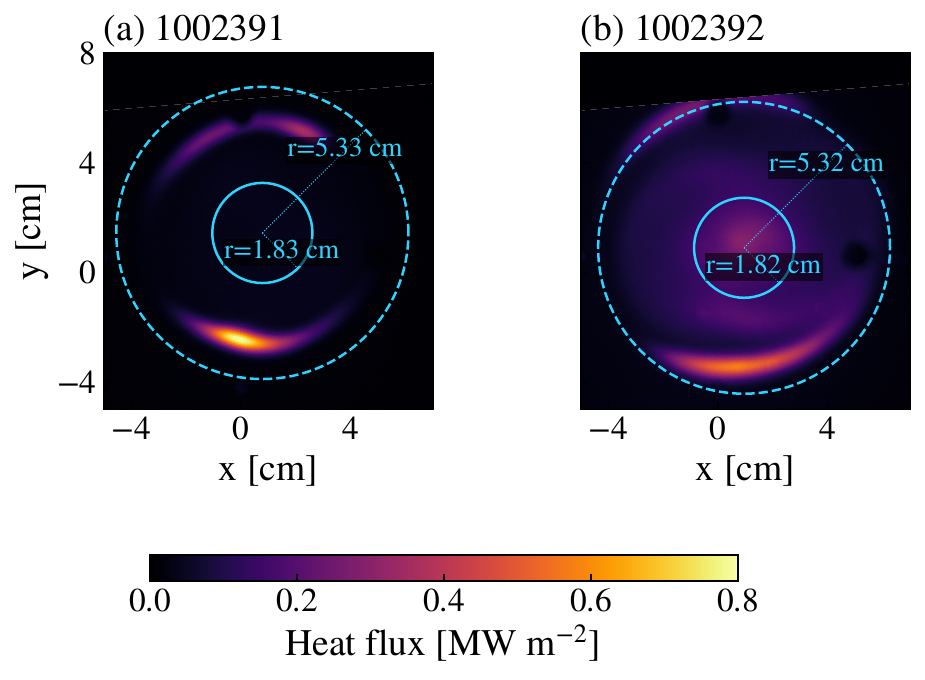}
\caption{{Registered dump heat flux for (a) low field and (b) high
field, averaged over frames 2--4 on a common linear scale. The solid and
dashed circles bound the regions magnetically corresponding to the target
integration regions (radii 1.83 and 5.33~cm at low field, 1.82 and 5.32~cm at
high field).
The rear-view dump image is reflected in $x$ to match the target-camera
orientation in Fig.~\ref{fig:target}.}}
\label{fig:dump}
\end{figure}

{The dump heat-flux maps in Fig.~\ref{fig:dump} remain edge peaked
at both fields. Higher field adds a broader interior component and raises
the outer-annulus power (Table~\ref{tab:power}), but the dominant upper
and lower lobes remain near the dump LUFS. Their maxima are distinct
from the projected hot window sector (Section~\ref{sec:window_to_dump_mapping}).
This favors interpreting the lobes as footprints of heating within the
source plasma, rather than direct counterparts of the window hot spots.
The dump samples both central and edge plasma leaving the source.
Downstream, the limiter and skimmers intercept outer flux tubes and
reduce the edge contribution transmitted to the target. The strong
high-field central heating at the target therefore complements the dump's persistent
edge-heating signature; the remaining target lobes show that downstream
interception does not remove all edge structure.}

{Table~\ref{tab:power} separates the central disk from the surrounding
annulus, using magnetically corresponding regions on the two end plates.
In the fixed target central disk ($r_t\leq1$~cm), power rises from
2.4 to 62~W, compared with 47 to 190~W in the surrounding annulus.
Central heating therefore grows more strongly than that in the outer region,
whereas most dump power remains in the annulus. The target receives a larger share
of the measured plate power at high field, but the dump remains the
stronger exhaust in all scanned scenario.}

\begin{table}[!htbp]
\caption{Deposited powers obtained by integrating the IR heat-flux maps over the selected target regions and their magnetically corresponding dump regions, averaged over frames 2--4. The target central disk has $r\leq1.00$~cm, and the annulus spans $1.00<r\leq2.88$~cm. }
\label{tab:power}
\begin{ruledtabular}
\begin{tabular}{lcrrr}
Plate & Shot & \shortstack{Central\\disk (W)} & \shortstack{Annulus\\(W)} & \shortstack{Total\\(W)}\\
\hline
Target & 1002391 & 2.4 & 47.3 & 49.8\\
Target & 1002392 & 62.1 & 190.1 & 252.2\\
Dump & 1002391 & 37.5 & 389.9 & 427.4\\
Dump & 1002392 & 200.7 & 884.4 & 1085.1\\
\end{tabular}
\end{ruledtabular}
\end{table}

\subsection{Comparison with thermal-sheath scaling}
\label{sec:sheath_results}

\begin{figure}[!htbp]
\centering
\includegraphics[width=\linewidth]{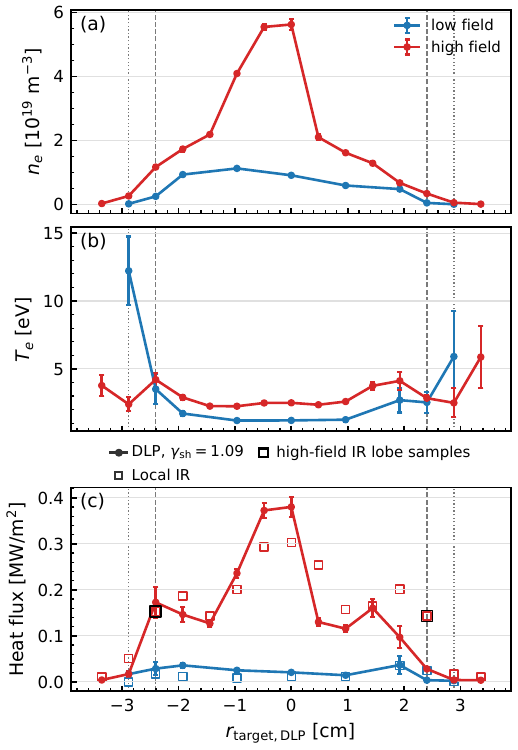}
\caption{{Target DLP density, temperature, and thermal-sheath heat flux
compared with IR measurements at low and high field. DLP positions along
the $-45^\circ$ chord are mapped along flux surfaces to the corresponding
target radius $r_{\rm target,DLP}$. The dotted vertical lines at $\pm2.88$~cm
are the images of the $\pm3.0$-cm probe positions, which coincide with the
outer boundary of the target annulus in Fig.~\ref{fig:target} and lie outside
the limiter-defined plasma radius (2.26~cm at low field, 2.44~cm at high
field). The sheath estimate uses the fitted coefficient $\gamma_{\rm eff}=1.09$. Open squares show local
IR samples; black squares identify additional high-field lobe samples.
The local sampling statistic is defined in Appendix~\ref{app:dlp_shadow}.}}
\label{fig:sheath}
\end{figure}

{Figure~\ref{fig:sheath} compares the DLP-derived thermal-sheath
estimate with nearby target IR measurements. Both increase strongly
with field, consistent with the $n_eT_e^{3/2}$ scaling. The fitted
sheath transmission coefficient, $\gamma_{sh}$, sets the normalization, so agreement in
magnitude is not an independent validation of the sheath model.
The comparison agrees better on one side of the profile and
underpredicts the heat flux by roughly a factor of five to seven on
the other. Azimuthal structure sampled
by a single probe chord and changes in sheath transmission may
contribute to this asymmetry. Sampling details are given in
Appendix~\ref{app:dlp_shadow}.}

\subsection{Window hot spots and magnetic/RF-sheath geometry}
\label{sec:window}

{Figure~\ref{fig:window} compares the measured window heat flux
with magnetic and antenna geometry.  Low-field
heating is broader and more intense. The axial line load peaks at
$z=0.9$~cm at high field and 2.7~cm at low field, within the low-$\psi_N$ region around the
magnetic minimum near $z=1$~cm. This is an axial correspondence with
the closest approach of the limiter-defined plasma boundary to the
window.}

{The black $q/q_{\max}$ contours enclose the measured hot regions;
the white $V_{\rm RF}/V_{\rm RF,max}$ contours describe the independently
normalized local RF-sheath amplitude estimate. Their maxima are not
co-located. The highest RF contours follow the projected helical
conductors at different azimuths, whereas the dominant measured heating
occupies the low-$\psi_N$ axial band. At the measured pointwise heat-flux
maximum, the normalized RF reference is only about 0.11 at both
fields. Thus the dominant heat-flux footprint does not
simply follow the largest modeled RF voltage. Some of the highest RF
contours lie outside the IR coverage, where the comparison cannot test
for heating.}

{This mismatch suggest secondary contribution from RF sheath on observed window hot spots: weaker footprint extensions approach the current-carrying
straps, and a finite RF-sheath estimate exists within the measured hot
region. The white contours represent a local RF-amplitude estimate,
not conductor potential, rectified DC voltage, or a calculated surface
heat flux. Field concentration, antenna currents, and the plasma
response can modify the sheath and particle supply
\cite{myra2021tutorial,Colas_2005}.}

{The closest LUFS--window separation is about 0.5~cm at low field
and {1.1}~cm at high field. This places the low-field window closer to
edge plasma. Proto-MPEX measurements found that window hot spots were
suppressed when this separation exceeded the plasma radial decay
length \cite{Caneses:2021}. Together, the larger low-field hear load and its concentration near the
closest plasma approach provide spatial evidence for thermal-sheath-driven
window heat loading. In this interpretation, edge plasma supplies
charged particles that deposit energy through the plasma sheath,
following the local dependence $q_{\rm sh}\propto n_eT_e^{3/2}$ for
fixed incidence, sheath transmission, and $T_i/T_e$. The smaller magnetic clearance
allows greater plasma access to the window. RF-induced changes in the
edge plasma or sheath may modify this thermal contribution.}

\subsection{Axial distribution of the window heat load}
\label{sec:window_axial}

\begin{figure*}[!tp]
\centering
\includegraphics[width=0.97\linewidth]{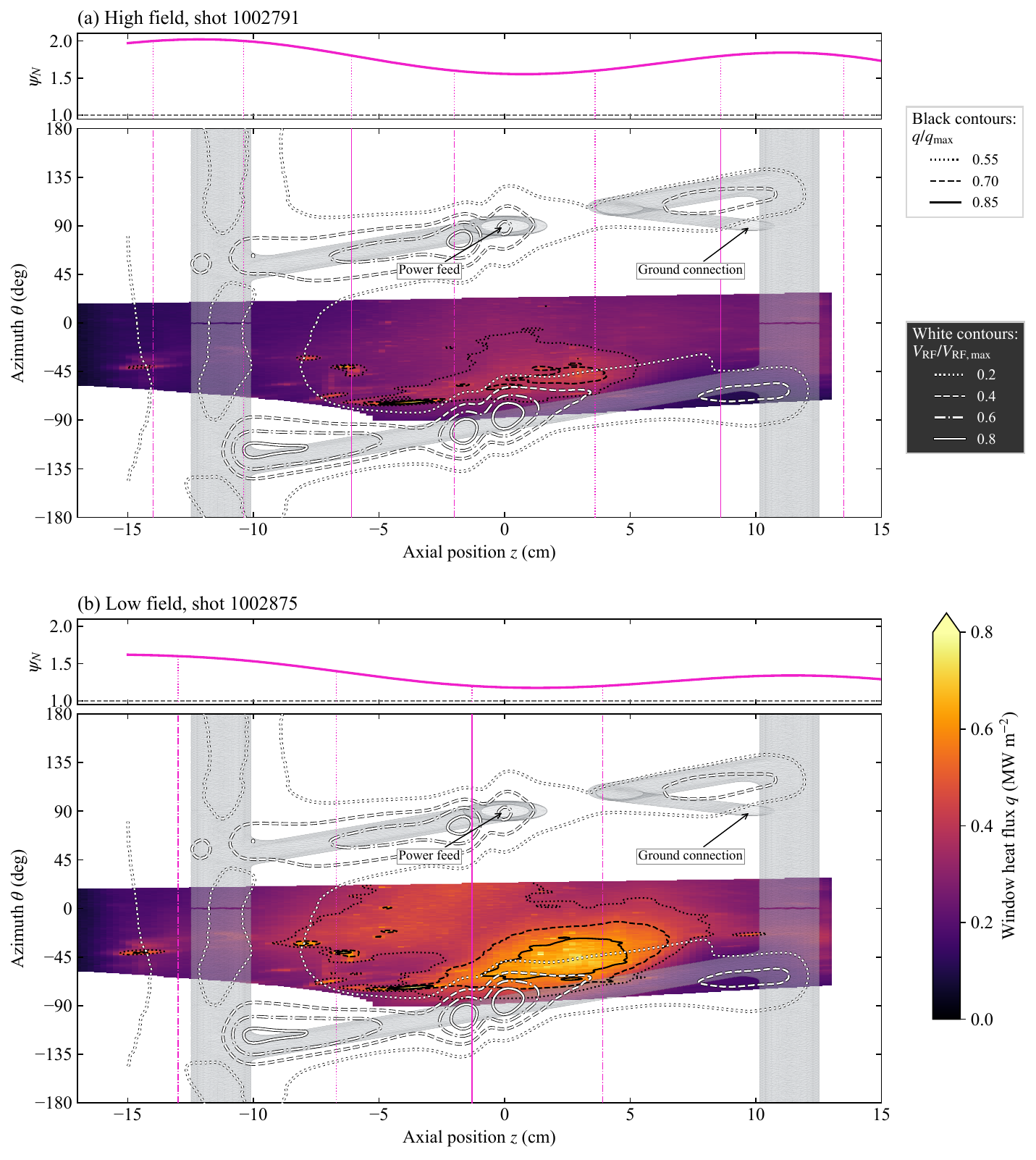}
\caption{{Registered window heat flux for (a) high-field shot 1002791
and (b) low-field shot 1002875. Colors use a common heat-flux scale;
white areas have no IR data. Gray geometry shows the antenna, black
contours show normalized measured heat flux, and white contours show
the normalized RF-sheath amplitude estimate. The magenta curves show
$\psi_N(z)$, with the LUFS reference at unity. The antenna center defines
$z=0$, and only the experimental IR map is shifted toward the dump,
placing its center at $z=-2$~cm. The magnetic and COMSOL references
are held fixed; $+z$ points toward the
limiter. Azimuth increases upward from $-180^\circ$ to $180^\circ$.}}
\label{fig:window}
\end{figure*}

\begin{figure}[!htbp]
\centering
\includegraphics[width=\linewidth]{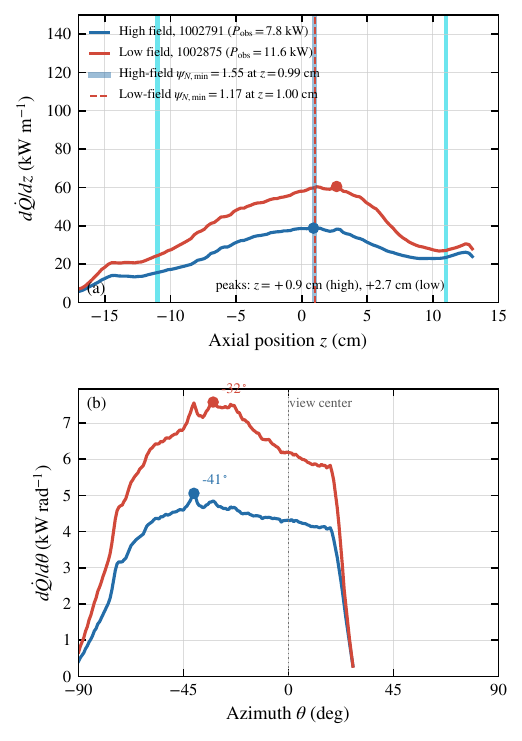}
\caption{{Integrated window heat load at high field (blue) and low
field (red): (a) axial line load and (b) azimuthal integral. Cyan bands
mark the antenna straps, the magenta line marks the magnetic minimum,
and the dotted line marks the nominal view center. The axial coordinate
uses the IR registration of Fig.~\ref{fig:window}, with antenna center
$z=0$ and IR center $z=-2$~cm. Only registered measurements enter the integrals.}}
\label{fig:windowprofile}
\end{figure}

{Figure~\ref{fig:windowprofile} integrates the registered IR samples.
Most observed window power is deposited between the antenna straps,
with the axial maximum near $z=0.9$~cm at high field and 2.7~cm at low field in the registered
coordinates shared with Fig.~\ref{fig:window}. The peak line load
is approximately {59}~kW~m$^{-1}$ at low field and {38}~kW~m$^{-1}$ at high
field; the low-field profile is also broader. The azimuthal maxima occur near $-41^\circ$ at
high field and $-32^\circ$ at low field.

Despite their different amplitudes, the axial and azimuthal profiles
have similar broad shapes. This suggests shared spatial organization of
the heating at the two fields. The common viewing mask also contributes
to the similarity and to the falloff at the view boundaries. }

\subsection{{Power accounting across surfaces}}
\label{sec:power}

{Table~\ref{tab:balance} compares the regional heat loads at the two
matched field settings. The observed window sector receives about
{11}~kW at low field and {8}~kW at high field, {24 and 6} times the analyzed
plate regions combined. Higher field reduces window loading while increasing
power delivered to both end plates. The target receives about 12\% and
23\% of the corresponding dump power at low and high field.

These regional measurements provide partial power accounting. Unobserved
window sectors, the limiter and skimmers, other components, radiation,
and RF-circuit losses remain beyond the scope of current work. Closing the balance requires
broader diagnostic coverage and additional modeling \cite{Showers:2018}.
The window powers retain the thermal-model uncertainties discussed in
Appendix~\ref{app:window_uncert}.}

\begin{table}[!htbp]
\caption{{Regional power accounting for the matched field settings.
Window values integrate all registered IR coverage in frames 15--18;
plate values are the selected-region integrals of Table~\ref{tab:power}.
The entries do not constitute a simultaneous whole-device balance.}}
\label{tab:balance}
\begin{ruledtabular}
\begin{tabular}{lcc}
 & Low field & High field\\
\hline
Forward RF power (kW) & {$\sim95$} & $\sim95$\\
Window, observed region (kW) & {11} & {8}\\
Dump, selected region (kW) & 0.43 & 1.09\\
Target, selected region (kW) & 0.05 & 0.25\\
Sum of measured regions (kW) & {12} & {9}\\
Fraction of forward power & {$\sim12\%$} & {$\sim9\%$}\\
\end{tabular}
\end{ruledtabular}
\end{table}

\section{Reduced magnetic field-line transport model}
\label{sec:reduced}

{{We use two geometric projections to compare the surface heat-flux maps.
The dump-to-target model uses the measured dump distribution as a reference
for a loss-free target prediction after limiter interception.  A
complementary window-to-dump projection locates equal-flux counterparts of
the observed window sector. {Together, the projections distinguish
plasma-borne plate loading from direct correspondence with window hot spots.} Both use the matched representative shots
described in Section~\ref{sec:geometry}.}}

\subsection{Dump-to-target heat-flux mapping}
\label{sec:dump_to_target_mapping}

{The reduced model tests whether magnetic connectivity alone maps the
measured dump heat flux onto the target. Each dump pixel is assigned to an
equal-$\psi$ target position by field-line mapping, with azimuth preserved.
With $\mu_j=|\bm b_j\cdot\bm n_j|$ at each plate ($j=d,t$), power conservation
in a loss-free flux tube, whose perpendicular area scales as $1/B$, gives}
\begin{equation}
 q_{n,t}^{(0)}(r_t,\theta)
 =q_{n,d}(r_d,\theta)\frac{B_t}{B_d}\frac{\mu_t}{\mu_d}.
 \label{eq:heat_flux_mapping}
\end{equation}
{For nearly normal incidence, $\mu_t/\mu_d\simeq1$, so the field ratio sets
the amplification and the coordinate map sets the area contraction; the
superscript $(0)$ marks a loss-free reference, not a measured flux. Flux tubes
outside the LUFS are intercepted by the limiter and skimmers and have no target
footprint, so the mapping and all comparisons below are restricted to the
LUFS. The model has no sources or sinks along the connection, no cross-field
transport, neutral interactions or evolving sheath.}

\begin{figure*}[!tp]
\centering
\includegraphics[width=0.7\linewidth]{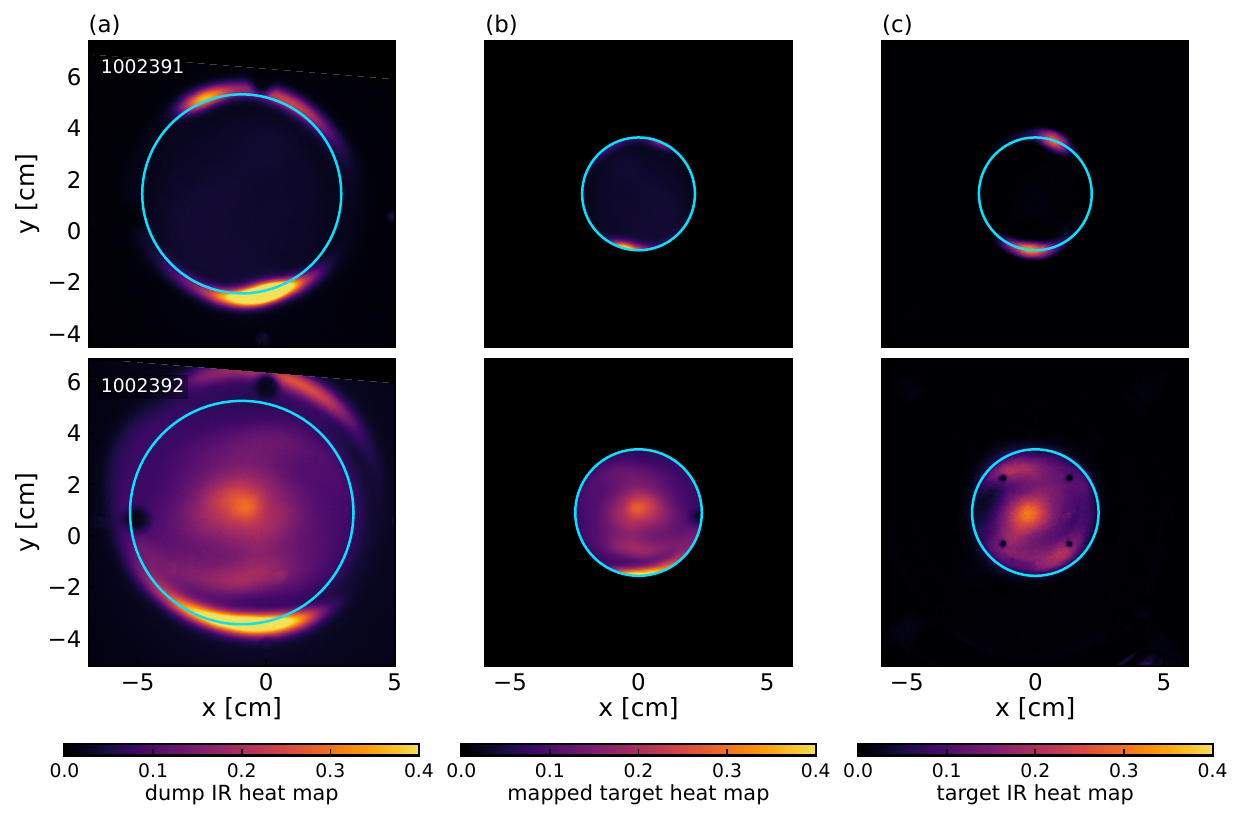}
\caption{{Measured dump IR heat flux (left), mapped target prediction
(center) and measured target IR heat flux (right) for low-field shot 1002391
(top) and high-field shot 1002392 (bottom), averaged over frames 2--4. Cyan
circles mark the target LUFS (radius 2.20 and 2.46~cm) and its dump
counterpart. The comparison is restricted to the common LUFS-limited
footprint.}}
\label{fig:reduced_maps}
\end{figure*}

{The full two-dimensional maps in Fig.~\ref{fig:reduced_maps} provide
the main test of the reduced model. We compare the mapped and measured heat flux over their common
LUFS-limited footprint. At high
field, the integrated powers are 0.253~kW mapped and 0.234~kW measured,
but the spatial correlation is only 0.49. At low field, the correlation
is higher (0.85), while the mapped power, 0.061~kW, exceeds the measured
0.024~kW by a factor of about 2.5. The broad weak mapped background
therefore contributes too much power even though the lobe locations
are similar. Agreement in total power and agreement in local heat flux
are distinct tests.}

\begin{figure*}[!tp]
\centering
\includegraphics[width=0.7\linewidth]{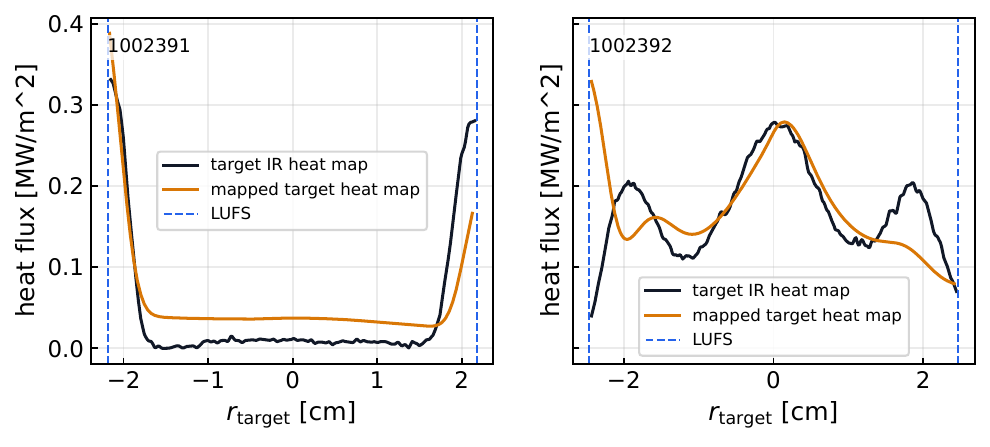}
\caption{{Measured target heat flux and dump-to-target mapped
reference along lineouts through the dominant measured lobes: low field
(left) and high field (right). Dashed lines mark the LUFS intersections.}}
\label{fig:reduced_profiles}
\end{figure*}

{The selected lobe lineouts in Fig.~\ref{fig:reduced_profiles}
show why the integrated agreement is incomplete. At high field, both
curves have a central maximum of approximately 0.28~MW~m$^{-2}$.
The measured outer shoulders occur near $r_t=\pm1.9$~cm, whereas the
mapped curve has a strong peak near $r_t=-2.4$~cm and lacks a
corresponding positive-side shoulder. At low field, both profiles
peak near $|r_t|=2.15$~cm, but the mapped positive-side lobe is about
0.17~MW~m$^{-2}$ compared with 0.28~MW~m$^{-2}$ measured.
These lineouts diagnose specific features; the two-dimensional
comparison remains the test of the complete footprint.}

{Within the LUFS, the central maximum and high-field integrated power
are consistent with the geometric reference, but the two-dimensional
residuals show that this does not establish negligible cross-field
transport. The largest discrepancies occur near the outer lobes and the
LUFS. Perpendicular transport can redistribute particles and energy
throughout the plasma; near the edge, coupling to flux tubes intercepted
by the limiter or skimmers can also remove them from the target-bound
plasma. The present heat-flux maps do not separate these effects from
sheath transmission, ionization, recycling, and charge exchange.}

\subsection{Window-to-dump geometric projection}
\label{sec:window_to_dump_mapping}

\begin{figure*}[!tp]
\centering
\includegraphics[width=0.99\linewidth]{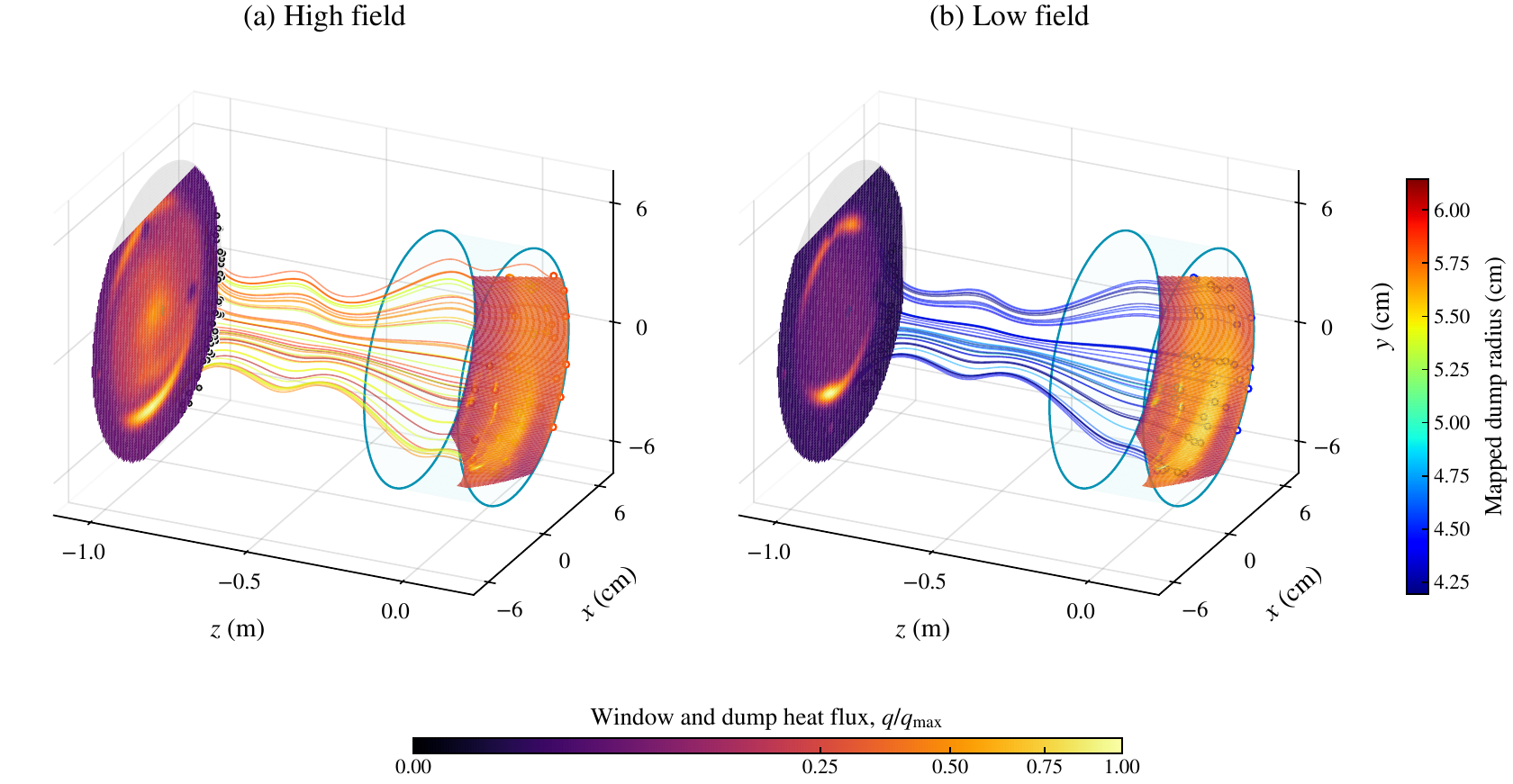}
\caption{{Window-to-dump magnetic projection for (a) high field and
(b) low field. Traced lines sample the hot window sector and are colored
by mapped dump radius; circles mark endpoints. Window and dump heat
fluxes are independently normalized. The cylindrical window and rear-view
dump orientation use the registration of Fig.~\ref{fig:window}.
Selection and display details are given in Appendix~\ref{app:window_uncert}.}}
\label{fig:window_to_dump}
\end{figure*}

\begin{figure*}[!tp]
\centering
\includegraphics[width=0.95\linewidth]{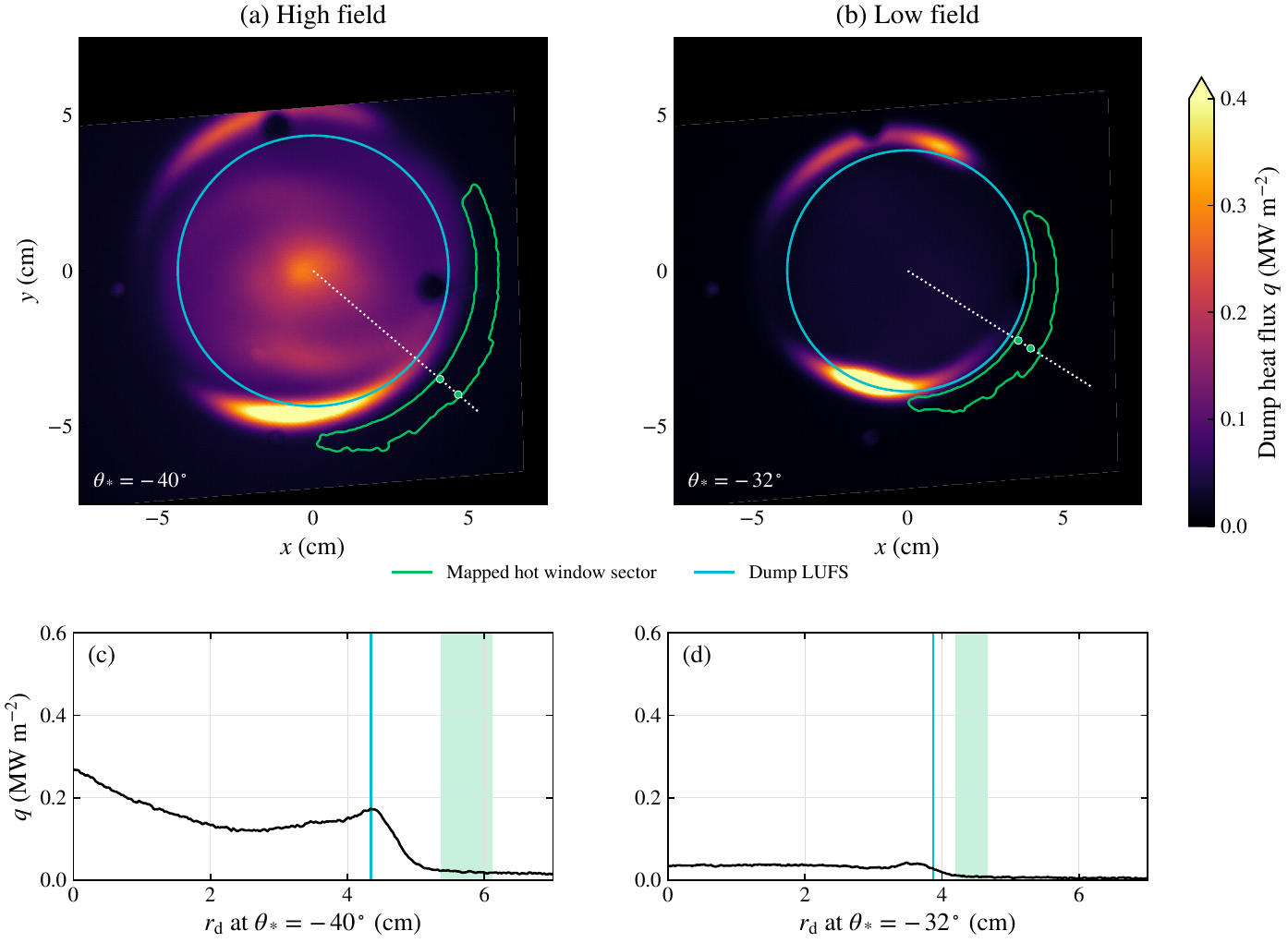}
\caption{{Dump-plane comparison at high field (a,c) and low field
(b,d). Upper panels show measured heat flux, the LUFS (cyan), and the
projected hot window sector (green). Dotted rays follow the peak window
meridians. Lower panels compare the dump heat flux along those rays with
the radial spread of the projected hot sector (green bands). The
projected sector differs from the dominant dump lobes near the LUFS;
selection details are given in Appendix~\ref{app:window_uncert}.}}
\label{fig:window_dump_connection}
\end{figure*}

{Figures~\ref{fig:window_to_dump} and~\ref{fig:window_dump_connection}
use the same fitted-camera window maps as Figs.~\ref{fig:window}
and~\ref{fig:windowprofile}. Each point $(R_{\rm w},\theta,z)$ is
projected at fixed device azimuth by solving
$\psi(r_{\rm d},z_{\rm d})=\psi(R_{\rm w},z)$. 

The projected hot window sector reaches the lower-right dump edge,
whereas the dominant upper and lower dump lobes lie near the LUFS.
Profiles along the peak window meridians in
Fig.~\ref{fig:window_dump_connection} place the projected hot sector
outside the lower-lobe maximum. Along these meridians, the green
mapped hot-sector bands lie at approximately {4.2--4.7}~cm at low field
and {5.4--6.1}~cm at high field, compared with dump LUFS radii of about
3.9 and 4.3~cm. These are positions relative to the adopted dump center,
not an inferred cross-field displacement. The projection also has no
matching upper-lobe footprint. Thus the window and dump heating maxima do not
share the direct magnetic correspondence suggested by their common
edge character. Footprint-selection details are given in
Appendix~\ref{app:window_uncert}.

{This spatial separation is consistent with the two dominant top and
bottom dump lobes being plasma-borne heat flux from the helicon source.
Recent three-dimensional RF modeling of Proto-MPEX suggests a possible
mechanism for azimuthally asymmetric edge heating: a higher-order
azimuthal mode spectrum combined with collisional absorption
\cite{Tierens:2026}. Whether this mechanism operates in Proto-Lite will be
investigated in future work.}}

\subsection{Density mapping as a particle-transport constraint}
\label{sec:density_transport}

\begin{figure*}[!tp]
\centering
\includegraphics[width=0.98\linewidth]{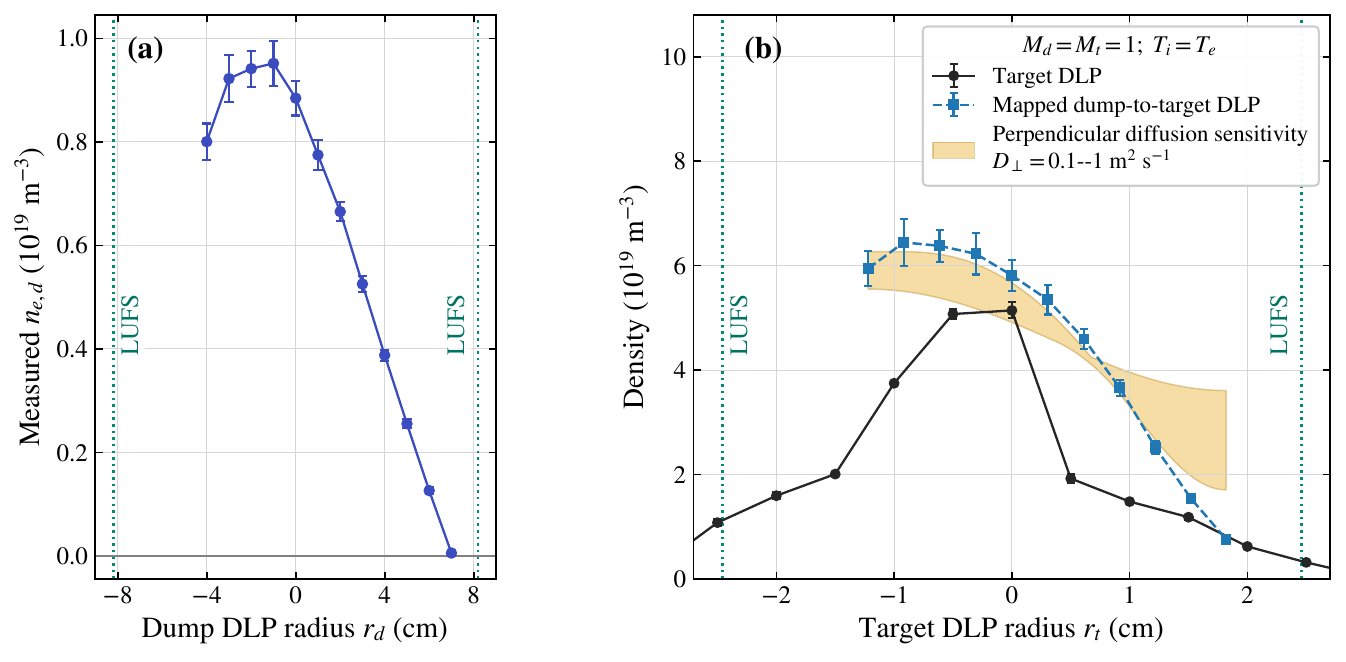}
\caption{{DLP density comparison for the nominal 0.5-s pulse.
(a) Dump profile along the horizontal chord. (b) Target profile along
the $-45^\circ$ chord (black), mapped dump-to-target reference (blue
dashed), and $D_\perp=0.1$--$1$~m$^2$~s$^{-1}$ sensitivity (orange).
The reference assumes $M_d=M_t=1$ and $T_i=T_e$. The sensitivity uses
the full resolved mapped interval and the transit-time assumptions in
Section~\ref{sec:density_transport}. Green lines mark the LUFS.
Error bars show temporal variability, with temperature variability also
propagated into the mapping. The shaded envelope is a parameter
sensitivity, not an uncertainty interval.}}
\label{fig:upstream_dlp}
\end{figure*}

{The high-field dump-side DLP profile (shots 1002771--1002788) is
mapped onto the target probe plane along equal-$\psi$ surfaces using
Eq.~(\ref{eq:ne_compression}) and compared with the target profile
(shots 1002372--1002387; Fig.~\ref{fig:upstream_dlp}). The dump profile
is sampled horizontally and the target profile along a $-45^\circ$ chord.
Equal-$\psi$ mapping selects corresponding flux surfaces but does not align
these sampled azimuths. Azimuthal nonuniformity can therefore contribute
to differences between the profiles, independently of parallel-flow or
cross-field transport effects. The dump-side
$T_e\approx0.9$--1.1~eV is below the central target value of approximately
2.3~eV. 

On axis, the mapped and measured densities are comparable, approximately
$5.8\times10^{19}$ and $5.1\times10^{19}$~m$^{-3}$, but their radial
shapes differ. This supports the mapped profile as a reference without
independently establishing equal exhaust fluxes or the assumed Mach
numbers.

To assess perpendicular redistribution across the full resolved mapped
profile, we use the one-dimensional transverse closure
$\Gamma_x=-D_\perp\partial n/\partial x$ and
\begin{equation}
\frac{\partial n}{\partial\tau}
=D_\perp\frac{\partial^2 n}{\partial x^2},
\qquad n(x,0)=n_{e,t}^{\rm ref}(x).
\label{eq:perpendicular_sensitivity}
\end{equation}
Here $x$ follows the measured chord and is plotted as $r_t$. The full
resolved mapped profile is used directly, with zero perpendicular flux
at its measured endpoints. This preserves its asymmetry and conserves
$\int n\,dx$ over the interval; it is a transverse sensitivity rather
than a cylindrical particle balance.

The RF pulse lasts 0.5~s. The diffusion exposure is an assumed parallel
transit time, $\tau=L/(M_0c_{s,0})\approx85$~$\mu$s, with $M_0=1$,
$L\approx1.3$~m measured from the window center to the target probe, and the
measured central target temperature. Evolving
over the full pulse would require continuous particle production and
exhaust. The orange envelope spans $D_\perp=0.1$--$1$~m$^2$~s$^{-1}$.
It smooths the mapped peak, giving an on-axis density of approximately
$(4.9$--$5.7)\times10^{19}$~m$^{-3}$ across the assumed diffusion range.
This spans the measured central density, but does not reproduce the full
target profile. Its dependence on the
assumed transit time and endpoint conditions prevents interpreting
this comparison as a measurement of $D_\perp$ or net particle loss.

The remaining differences may reflect unequal exhaust partition,
Mach numbers different from those assumed, perpendicular transport,
volumetric sources and sinks, and azimuthal structure sampled by the
horizontal dump and $-45^\circ$ target DLP chords.}

\section{Discussion and conclusions}
\label{sec:discussion}

{Proto-Lite is built to accelerate MPEX commissioning. The results
are therefore discussed in terms of their implications for MPEX
operation, diagnostics, and modeling.}

{The field scan and plate IR maps
(Figs.~\ref{fig:bscan}--\ref{fig:dump}) link the plasma state to the
heat-load pattern. Raising the source field from {32.8} to 52.8~mT increases
$n_e$ more than sixfold and roughly doubles $T_e$. The target changes
from two edge-peaked lobes to a broad central component with retained 
edge heating, consistent with a denser, centrally heated helicon regime
and the qualitative coupling trend observed in Proto-MPEX
\cite{Piotrowicz:2018a}. The highest-field scan point falls below the
rising density trend, possibly reflecting the transmitter-power limit
reported for Proto-Lite \cite{Larson2026MPEXResearchPlan}. For MPEX,
these observations favor higher field under the helicon antenna within
the transmitter and wave-coupling limits. Central density, target power
delivery, and source-component heat loading should be assessed together when
selecting the operating point. The present scan supports this operating
direction without establishing an optimum field for MPEX.}

{More power reaches the dump than the target. In the magnetically
corresponding regions of Table~\ref{tab:power}, the target receives about
12\% of the dump power at low field and 23\% at high field. Target power
increases about fivefold between these settings, compared with a factor
of 2.5 at the dump, but the dump remains the stronger exhaust and stays
edge dominated. Interception of outer source flux tubes explains part
of the contrast in edge structure. It cannot, however, explain all the
upstream--downstream imbalance: the LUFS-restricted comparison also
shows unequal loading on flux tubes that clear the limiter. Unequal
source partition, cross-field transport, radiation, charge exchange, and
changes in sheath transmission may contribute. The regional power
ratios are not source-to-target efficiencies. For MPEX, the upstream
dump must enter source power accounting and be sized and cooled for its
expected heat load; target performance alone does not characterize the
source exhaust.}

{The window dominates the measured regional loading
(Table~\ref{tab:balance}). Its observed sector, about one quarter of the
surface, receives an estimated {11~kW at low field and 8~kW at high
field}, {24 and 6 times} the combined plate-region
powers. The measured regions account for approximately {12\% and 9\%}
of nominal forward RF power. The remainder is not assigned among the
unobserved window, limiter, skimmers, other components, radiation, and
RF-circuit losses. For MPEX, source-region surfaces must therefore enter
the power accounting alongside the target. Full-circumference window
views and IR coverage of the limiter, skimmers, and nearby PFCs are
needed \cite{Showers:2018}, particularly where a limiter-limited
configuration intercepts edge-connected power. An independent
absorbed-power measurement is also needed to distinguish plasma power
from the forward RF reference.}

\paragraph*{{Thermal-sheath-driven heat loading.}}
{The window results provide spatial evidence for thermal-sheath-driven
heat loading: the low-field window receives the larger load, and heating
concentrates in the low-$\psi_N$ region where the limiter-defined plasma
boundary approaches the window most closely. The closest LUFS--window
gap increases from about 0.5~cm at low field to {1.1}~cm at high field,
while the peak axial line load falls from approximately {59 to
38}~kW~m$^{-1}$. In a thermal-sheath interpretation, the edge plasma
supplies charged particles to the surface, with sheath-mediated energy
deposition scaling as $q_{\rm sh}=\gamma_{\rm sh}n_e eT_ec_s$
[Eq.~(\ref{eq:sheath})], with local incidence and sheath transmission
also determining the surface-normal load. The smaller gap permits greater plasma access
to the window and is consistent with its larger low-field heat load.
The target DLP shows the expected increase with $n_eT_e^{3/2}$, but its
fitted $\gamma_{\rm eff}=1.09$, below the classical value near 7,
calibrates the magnitude rather than independently validating sheath
transmission. Window-local $n_e$, $T_e$, and flow are not measured, so
the thermal contribution cannot yet be calculated independently.}

{With the IR registration used in Fig.~\ref{fig:window}, the window
line-load maxima at $z=0.9$ and 2.7~cm (high and low field) lie within about 2~cm of both the magnetic minimum near
$z=1$~cm and the antenna center at $z=0$.
Extensions toward the projected current straps and a finite RF-sheath
estimate away from the conductors leave an additional RF-sheath
contribution possible. The axial correspondence therefore supports
thermal-sheath-driven loading without uniquely separating thermal and
RF effects. The similar broad axial and azimuthal profile shapes at
both fields suggest shared spatial organization, partly influenced by
the viewing mask; they do not determine local connection lengths or
explain azimuthal localization. For MPEX, LUFS--window clearance is an
important control on thermal plasma access, but predicting absolute
window heat flux and azimuthal hot spots still requires coupled
edge-plasma and sheath modeling.}

{Within the LUFS, the reduced dump-to-target model captures the
high-field central heat flux, approximately 0.28~MW~m$^{-2}$ on the
selected lineout, and gives comparable integrated powers: 0.253~kW
mapped and 0.234~kW measured. This agreement supports magnetic geometry
as a useful reference for the central load and is consistent with weak
cross-field transport of the central plasma over the 0.5-s pulse. For MPEX,
a reduced-order model of this kind offers a fast way to map heat loads to various
plasma-facing components. Accurate prediction of edge heat loads and power
sharing, however, requires cross-field transport, neutral interactions,
limiter and skimmer interception, and sheath physics.}

{The window-to-dump projection distinguishes the observed window
hot spots from the dominant dump lobes
(Figs.~\ref{fig:window_to_dump} and~\ref{fig:window_dump_connection}).
The projected hot sector reaches the lower-right dump edge, outside
the lower-lobe maximum, while the upper dump lobe has no corresponding
footprint from the observed hot window sector. The dominant dump lobes
instead lie near the LUFS, whose dump radii are about 3.9~cm at low
field and 4.3~cm at high field; the projected hot-meridian bands lie
farther out, near 4.2--4.7 and 5.4--6.1~cm, respectively.
Registration and magnetic-model uncertainties limit the precision of this
separation. In general, on Proto-Lite and for MPEX, dump IR carries two
kinds of information: the edge heat loading that also reaches the window,
and the effects of wave--plasma coupling, such as azimuthally asymmetric
edge heating, on the plasma delivered to the dump. With the present partial
window view these cannot be separated; doing so requires full-circumference
window coverage. Dump IR is therefore a useful but imperfect indicator of
source-region loading with current settings. Target IR measures the plasma transmitted past the
limiter and skimmers and is less sensitive to the intercepted,
window-connected edge component. Neither plate replaces direct window IR
for its spatial heat load or absolute power.}

{The density mapping provides a complementary particle-flow
reference (Section~\ref{sec:density_transport}). Including the measured
probe-plane temperatures at assumed equal Mach numbers gives central
mapped and measured densities of approximately $5.8\times10^{19}$ and
$5.1\times10^{19}$~m$^{-3}$. The profiles still differ away from the
center. The assumed $D_\perp=0.1$--$1$~m$^2$~s$^{-1}$ sensitivity
smooths the mapped peak and spans the measured central density without
reproducing the full target profile. The horizontal dump scan and
$-45^\circ$ target scan also sample different azimuths, so azimuthally
asymmetric structure can contribute to the differences. These comparisons
do not determine particle-loss fractions or separate perpendicular
transport from exhaust partition, volumetric sources and sinks, and
parallel-flow assumptions. For MPEX, Mach-probe measurements and
simultaneous upstream and downstream profiles would constrain the flow
and exhaust partition rather than attributing all density differences to
transport, and DLPs along multiple azimuthal lines or fast-camera imaging
would resolve azimuthally asymmetric structures.}

{Three-dimensional RF calculations for Proto-MPEX
\cite{Tierens:2026} provide plausible mechanisms for the dump's edge
signature. Higher azimuthal modes tend to localize near the edge, and
mode superposition can produce non-axisymmetric absorption even with
axisymmetric prescribed plasma profiles. Collisional absorption depends
on density, temperature, and neutrals and need not increase monotonically
with collision frequency. These mechanisms can heat edge plasma without
a direct connection to a window hot spot; two dump lobes alone do not
identify a unique mode spectrum. Window deposition further involves
coupled plasma--sheath, plasma--neutral, and plasma--material interactions.
Sheaths regulate incident particle energy, while ionization, charge
exchange, recycling, and the coating and substrate response affect the
inferred heat load. For MPEX, predictive power sharing requires coupled
RF--plasma transport, neutral, sheath, and material-response modeling at
the relevant conditions. A case-specific iterative COMSOL--HERMES
treatment \cite{Kumar2026ProtoMPEX} will be reported separately.}

{The main diagnostic limitation is the lack of plasma measurements
on the window-connected flux tubes. The limiter intercepts these outer
tubes before they reach the target, so the target DLP does not measure
the edge plasma loading the window. Near the dump, magnetic expansion
reduces the density and limits the probe's sensitivity to this edge
population. For MPEX, a radial probe closer to the source, combined
with parallel-flow measurements, would constrain the plasma supplying
the window heat flux. Plate thermal transients and the model-dependent
window inversion remain additional uncertainties
(Section~\ref{sec:ir_method} and
Appendices~\ref{app:window_model}--\ref{app:window_uncert}). Fluoroptic
checks of window thermometry \cite{Larson2026MPEXResearchPlan} and
independent absorbed-power measurements would strengthen the regional
power estimates.}

{The operational implication for MPEX is to pursue the denser,
centrally heated regime while monitoring upstream exhaust and
source-component limits alongside target delivery. Dump, target, and
window IR have complementary roles; broader coverage and source-region
plasma measurements are needed to close the power balance and test
predictions of edge loading. AI surrogates based on variational
autoencoders, trained on Proto-Lite experimental and simulation data,
are being developed to scan operating conditions and optimize central
heating and target delivery within component limits. Their predictive
use at the edge depends on the high-fidelity physics and diagnostic
coverage that the reduced model does not provide.}

\appendix
\renewcommand{\thefigure}{\Alph{section}\arabic{figure}}
\renewcommand{\theHfigure}{appendix.\Alph{section}.\arabic{figure}}
\section{{Window thermal model and inversion}}
\setcounter{figure}{0}
\label{app:window_model}

\paragraph*{Model and inversion.}
{The window is a coated dielectric, so its heat flux is inferred from
one-dimensional transient conduction through the coating and ceramic wall. This
extends the single-slab model of the Proto-MPEX AlN window
\cite{Caneses:2021} to two layers. At each pixel independently, we recover
$q(t)$ from the measured surface temperature by solving the inverse
heat-conduction problem (``the inversion''). In each layer $j$ (coating or
Si$_3$N$_4$ substrate),}
\begin{equation}
 \rho_j c_{p,j}\frac{\partial T_j}{\partial t}
 =\frac{\partial}{\partial x}
 \left(k_j\frac{\partial T_j}{\partial x}\right),
 \label{eq:window_heat}
\end{equation}
{where $x$ is the coordinate through the wall thickness ($x=0$ at the
plasma-facing surface, $x=L$ at the outer surface). The wall starts at
$T(x,0)=T_0$. The boundary conditions are
$-k\,\partial T/\partial x\,|_{x=0}=q(t)$ and
$\partial T/\partial x\,|_{x=L}=0$: the air gap and antenna are treated as
insulating, so all absorbed energy heats the wall. Temperature and heat flux
are continuous across the bonded interface (perfect contact).}

{The model has a 0.10-mm {Ta$_2$O$_5$} surface layer and a
{6.35-mm} Si$_3$N$_4$ substrate, with $(\rho,c_p,k)=({8200}~{\rm kg\,m^{-3}},
{306}~{\rm J\,kg^{-1}\,K^{-1}},{0.65}~{\rm W\,m^{-1}\,K^{-1}})$ and
$(3210~{\rm kg\,m^{-3}},700~{\rm J\,kg^{-1}\,K^{-1}},
30~{\rm W\,m^{-1}\,K^{-1}})$, respectively, taken as temperature independent
{(bulk density and handbook heat capacity for Ta$_2$O$_5$; the conductivity is an
assumed value within the plausible 0.3--1~W~m$^{-1}$~K$^{-1}$ range for a
plasma-sprayed oxide, not a measurement)}.
Radiative losses are neglected: at the largest temperature rises
($\approx180$--$215$~K) they are about 3~kW~m$^{-2}$, below 1\% of the
MW~m$^{-2}$ fluxes involved. The adiabatic outer surface represents the
Proto-Lite configuration \cite{Larson2026MPEXResearchPlan}: unlike the
water-cooled MPEX launcher, there is no water layer or second ceramic layer, and
the air gap (about 8~mm radially) has a thermal resistance about three orders
above that of the ceramic wall. Heat transfer across the gap and axial
conduction into the end supports are neglected over the analyzed pulse. Finite
volumes give the linear response $\Delta\bm T=\bm G\bm q$, and the heat-flux
history is recovered with second-difference regularization,}
\begin{equation}
 \widehat{\bm q}=\mathop{\rm arg\,min}_{\bm q}
 \left\{\|\bm G\bm q-\Delta\bm T\|_2^2
 +\lambda\|\bm D_2\bm q\|_2^2\right\},
 \label{eq:window_inverse}
\end{equation}
{with $\lambda=10^{-3}$. Ref.~\cite{Caneses:2021} instead minimizes the
residual by conjugate gradients with the closed-form single-slab Green's
function; both are regularized deconvolutions, and the present one treats two
layers numerically.}

\begin{figure*}[!tp]
\centering
\includegraphics[width=0.96\linewidth]{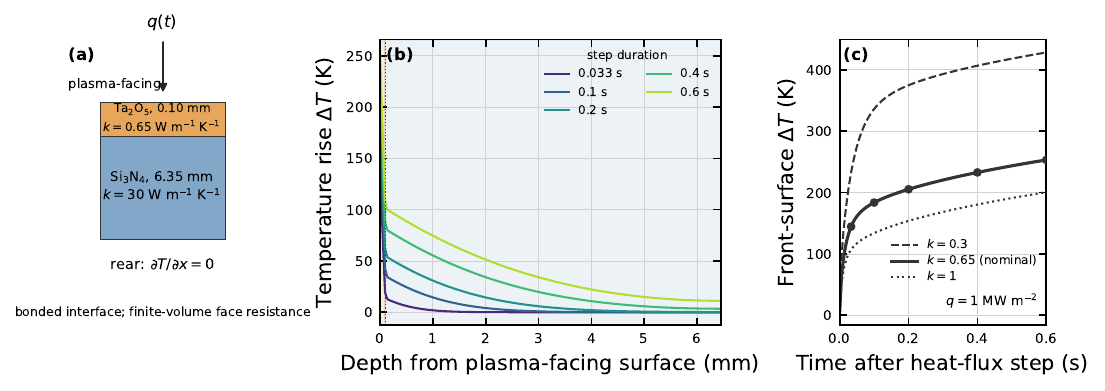}
\caption{{One-dimensional transient thermal model for the window heat-flux
inversion. (a) The Ta$_2$O$_5$ coating ({$k=0.65$~W~m$^{-1}$~K$^{-1}$}; thickness
exaggerated) receives $q(t)$ and is bonded to the Si$_3$N$_4$ wall, with an
adiabatic antenna-side boundary. (b) Temperature-rise profiles through the
{6.45-mm} stack after a constant 1~MW~m$^{-2}$ step; the dotted line marks the
coating--substrate interface. (c) Plasma-facing surface-temperature response
{for $k=0.65$ (solid), 0.3 (dashed) and 1 (dotted)~W~m$^{-1}$~K$^{-1}$}.
Times are measured from the start of the step.}}
\label{fig:windowdiffusion}
\end{figure*}

\paragraph*{Why a transient model is needed.}
{The substrate diffusivity is $\alpha=k/(\rho c_p)=1.34\times10^{-5}$
m$^2$~s$^{-1}$, giving a through-thickness diffusion time
$t_{\rm diff}=L^2/\alpha\simeq{3.0}$~s \cite{Caneses:2021,Bergman2011}, about six
times the 0.48~s of the 6-mm AlN window of Ref.~\cite{Caneses:2021} because the
conductivity is six times lower. For a constant 1~MW~m$^{-2}$ step
(Fig.~\ref{fig:windowdiffusion}b), the front surface has risen by about {253}~K at
0.6~s, {153~K of it across the coating (428 and 201~K for $k=0.3$ and
1~W~m$^{-1}$~K$^{-1}$; Fig.~\ref{fig:windowdiffusion}c)}, while the substrate rear has risen by only about {11}~K, so a
lumped-capacitance treatment would be inadequate. Because $t_{\rm diff}$ exceeds
the analyzed interval, the window behaves nearly as a semi-infinite solid and
the adiabatic outer boundary has little influence. The front-surface response
(Fig.~\ref{fig:windowdiffusion}c) grows approximately as $\sqrt t$ and defines
$\bm G$. The step illustrates the model response and is not fitted to data. The
same properties, boundary conditions and $\lambda$ are applied to all valid
pixels in both shots, so differences between the footprints reflect the measured
temperature histories under a common model.}

\paragraph*{Timing reference.}
{Model times in Fig.~\ref{fig:windowdiffusion} are measured from the start
of heating, whereas the camera record begins earlier. In both shots the
reconstructed heating rate rises sharply between the frames at 0.166 and
0.199~s, so heating onset is taken as $\approx0.2$~s, and it falls through zero
at $\approx0.64$~s. The duration of about 0.44~s matches the high-power flat-top
that follows the low-power ($\approx12$~kW) seed phase
\cite{Larson2026MPEXResearchPlan} and the 0.4--0.5~s pulse length in
Table~\ref{tab:operating}. The heating rate peaks at $\approx0.23$~s (46.6 and
75.8~kW for shots 1002791 and 1002875) and then decays, as for the
breakdown-period spike reported for Proto-MPEX \cite{Caneses:2021}. The analyzed
frames, about 0.3--0.45~s after onset, follow this spike and lie within the
0--0.6~s range of Fig.~\ref{fig:windowdiffusion}; over them the heating rate
falls by a further 8--10\%.}

\section{{Uncertainties of the window heat-flux reconstruction}}
\setcounter{figure}{0}
\label{app:window_uncert}

{The absolute heat flux, and to a lesser degree its localization, depend on
the thermal properties of the plasma-sprayed Ta$_2$O$_5$ coating and on how well
it is bonded to the Si$_3$N$_4$ wall; neither was measured. Thin surface layers of unknown thickness and heat transmission are a
known source of error in IR heat-flux inversion and can produce
spurious negative fluxes \cite{Lau:2020}. Three effects are not
captured by the perfectly bonded model with {the nominal $k=0.65$~W~m$^{-1}$~K$^{-1}$}.
(i)~\emph{Coating conductivity:} {the value is assumed within 0.3--1, and part of the
temperature rise occurs across the coating, so $k$ sets the flux scale.}
(ii)~\emph{Interfacial resistance} $R_{\rm c}$ from porosity, voids,
microscopic gaps or incomplete adhesion; for a gap of thickness $d$,
$R_{\rm c}\approx d/k_{\rm air}\approx4\times10^{-5}$~m$^2$~K~W$^{-1}$ for
$d=1~\mu$m, an order-of-magnitude estimate since continuum conduction in air
becomes inaccurate near micrometre gaps. (iii)~\emph{Lateral non-uniformity} of
coating thickness, porosity and contact quality.}

{{Repeating the inversion for the whole pulse with $k=0.3$ and 1 changes the
integrated window power from 11.2 to 6.4 and 14.3~kW at low field and from 7.5 to
4.3 and 9.6~kW at high field ($-43\%$ to $+28\%$), and the peak flux from 0.90 to 0.52 and
1.15~MW~m$^{-2}$ (low field) and from 0.77 to 0.44 and 0.98~MW~m$^{-2}$ (high field). The footprint is
essentially unchanged.} Effect (ii) acts in the same way as a lower $k$: it adds thermal resistance in series
with the substrate, so a measured surface temperature corresponds to a smaller true flux than the
model infers. To indicate its magnitude, the forward model for a constant
1~MW~m$^{-2}$ step was re-evaluated with $R_{\rm c}$ inserted at the
coating--substrate interface and the coating heat capacity unchanged, using
illustrative, unmeasured values $R_{\rm c}=10^{-5}$ and $10^{-4}$~m$^2$~K~W$^{-1}$.
Relative to the adopted model, the front-surface temperature rise at 0.3--0.45~s
{is 1.04 times larger for $R_{\rm c}=10^{-5}$ and 1.40--1.42 times larger for $R_{\rm c}=10^{-4}$;
$k=0.3$ alone gives 1.73--1.78 and $k=1$ gives 0.76--0.78, and the largest combination
($k=0.3$, $R_{\rm c}=10^{-4}$) gives 2.1--2.2. For $R_{\rm c}=10^{-4}$ the ratio
reaches about 1.4 within 0.1~s and stays nearly constant afterwards.} These are
step-response ratios, not
repeated inversions. The tests show
the sensitivity and a possible upward bias, but they do not bound an arbitrary
recovered history; that requires repeating the inversion with the alternative
properties and $R_{\rm c}$ in $\bm G$. The fluxes and powers in
Section~\ref{sec:window} are therefore model-dependent estimates, not
established upper bounds.}

{Lateral variations of $R_{\rm c}$ or thickness would change the apparent
flux locally by factors of the same kind, so a hot spot could partly reflect a
patch of higher series resistance. Hot-spot positions relative to the $\psi_N$
minima (defined in Section~\ref{sec:mapping_method}) are therefore interpreted
with the common-model comparison of the two shots, which is less sensitive to a
uniform bias than the absolute magnitudes, but not to non-uniform coating.}

{Further uncertainties: (iv)~\emph{Temperature calibration.} The
radiometric temperature depends on the effective emissivity at the
$\approx12^\circ$ viewing angle and on the ZnSe viewport transmission and mirror
reflectivity. For AlN the emissivity was 0.55 at $12^\circ$ against 0.9 at
normal incidence \cite{Caneses:2021}. {Emissivity varies strongly with
material and finish, from about 0.3 for tungsten to 0.75 for graphite and
silicon carbide \cite{Lau:2020}, so the AlN value is not transferable to the
coated Si$_3$N$_4$ window without calibration.} The inferred temperature rise,
and hence the flux, scales with the ratio of the true to the assumed
emissivity, so the sign of the bias depends on the setting and may partly
offset (i) and (ii). {Parasitic reflections of emission from other heated
surfaces (limiter, dump, target) raise the apparent temperature and bias the
flux upward \cite{Lau:2020}; no ray-tracing estimate exists for the window
view, so this bias is not quantified.}
(v)~\emph{Constant properties} while the surface rises by up to $\approx200$~K.
(vi)~\emph{One-dimensional conduction:} each pixel is inverted independently, so
features narrower than the penetration depth
($\sqrt{\alpha t}\approx2$--3~mm) are smoothed. {Lateral conduction is
otherwise small: the diffusion time $w^2/\alpha$ is about 7.5~s for a 1-cm
feature and 1.9~s for 0.5~cm, against the 0.3--0.45~s analyzed.} Further
sources are the
cylindrical projection (the $q$-weighted azimuth of the hot band varies by about
$12^\circ$, or 1.3~cm of arc, over $|z|<10$~cm, identically in both shots,
suggesting a residual projection or registration error that affects hot-spot
positions more than amplitudes), the regularization strength, and the neglected
heat transfer across the air gap and into the end supports.}

\section{{DLP sampling chord and probe shadow}}
\setcounter{figure}{0}
\label{app:dlp_shadow}

\begin{figure}[!htbp]
\centering
\includegraphics[width=\linewidth]{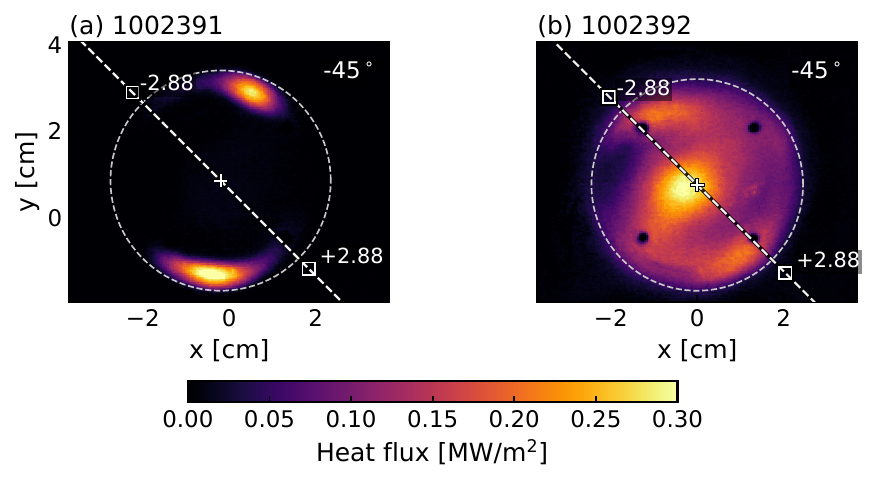}
\caption{{Target heat-flux maps and mapped $-45^\circ$ DLP scan chord for the
low- and high-field cases.}}
\label{fig:dlp_path}
\end{figure}

\begin{figure}[!htbp]
\centering
\includegraphics[width=0.6\linewidth]{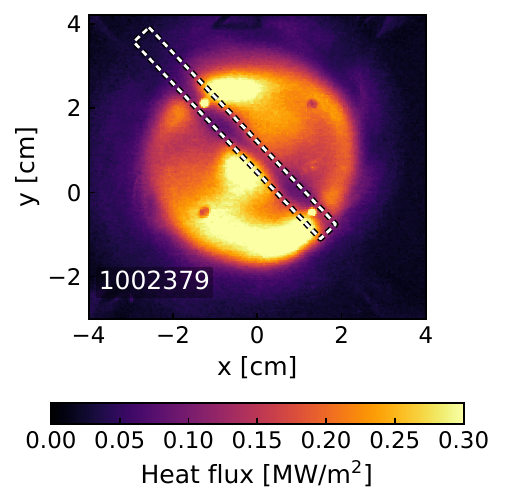}
\caption{{Reference IR map used to identify the DLP shadow on the target{; the
dotted white outline marks the registered shadow mask}.
The registered mask does not overlap the dominant heat-flux lobes in the
comparison shots.}}
\label{fig:shadow}
\end{figure}

{The DLP scan chord at $-45^\circ$ is mapped onto the target IR maps along
equal-$\psi$ surfaces (Fig.~\ref{fig:dlp_path}). The probe's physical footprint
is identified from the IR shadow it casts in reference shot 1002379
(Fig.~\ref{fig:shadow}). Applied to the comparison shots, the registered mask
lies outside the dominant heat-flux lobes, so the IR values compared with the
DLP estimate in Section~\ref{sec:sheath_results} are taken from points along the
mapped chord, not from the lobes.}

\section{{Window sheath estimate along the antenna footprint}}
\setcounter{figure}{0}
\label{app:rf_footprint}

\begin{figure}[!htbp]
\centering
\includegraphics[width=\linewidth]{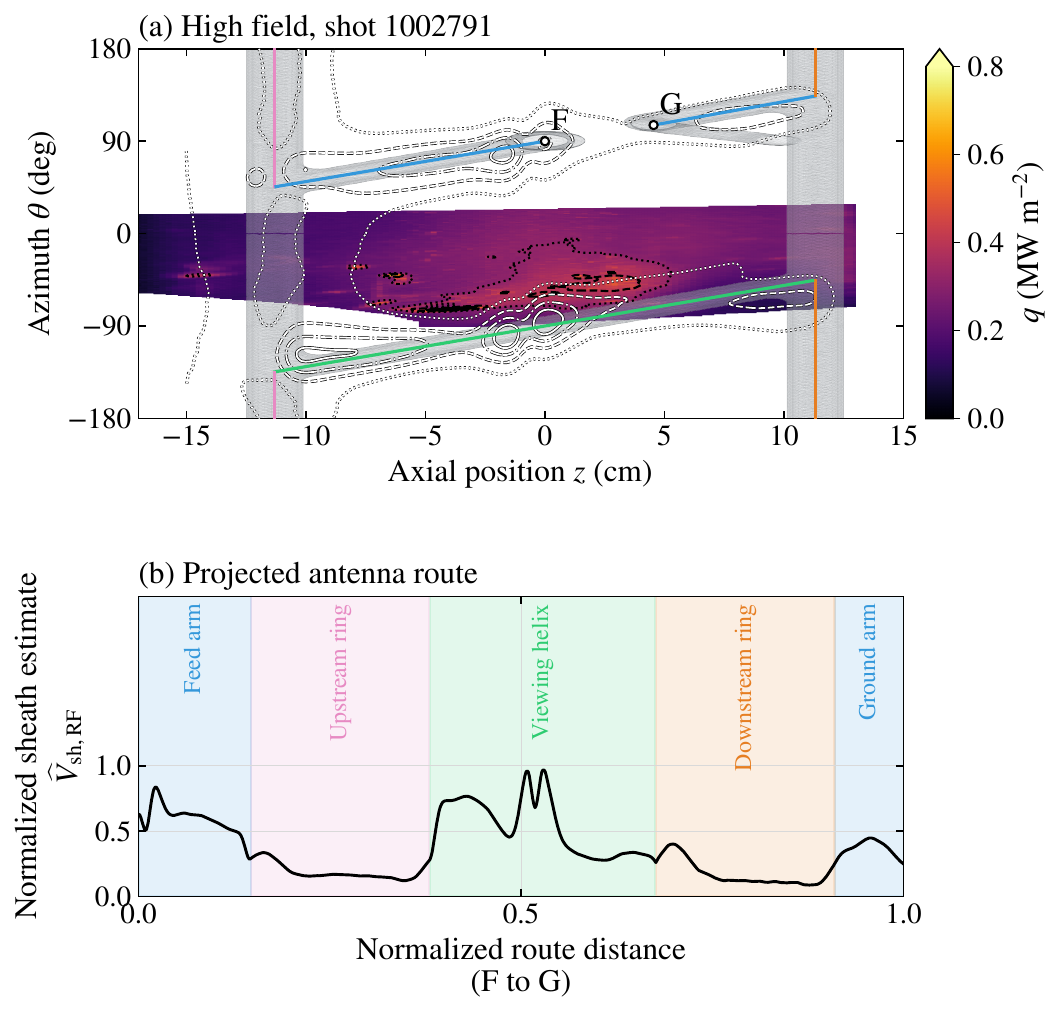}
\caption{{Window RF sheath estimate beneath a selected antenna footprint.
(a) High-field window heat flux and antenna projection, with the contours and
normalization of Fig.~\ref{fig:window}; colored segments mark the route between
the power-feed connection F and the grounded-strap junction G. (b) The smoothed
local estimate $\widehat V_{\rm sh,RF}=\mathcal S[V_{\rm sh,RF}]/
\max_{\theta,z}\mathcal S[V_{\rm sh,RF}]$ along the radially projected route,
where $\mathcal S$ is the Gaussian display smoothing of
Section~\ref{sec:window_method}. Distance is arc length on the window,
normalized to the route length, increasing from F to G; the color band marks the
arms, rings and helix in (a). The curve is a window-sheath RF amplitude
estimate, not conductor potential; ring-current splitting and the
capacitive/inductive partition are not determined.}}
\label{fig:rf_footprint}
\end{figure}

{Figure~\ref{fig:rf_footprint} distinguishes the local window-sheath
estimate of Eq.~(\ref{eq:rf_window_estimate}) from a conductor-voltage profile.
The route runs from the feed F (left) through the feed-side arm and upstream
ring, along the viewing-side helix, and through the downstream ring and
ground-side arm to G (right). Ring positions and helical centerlines are taken
from the COMSOL antenna mesh and radially projected onto the window. The route
follows one half of each ring; ring currents can split, so it is not a measured
current path. With $+z$ toward the limiter, the ground bond is at $z=+9.82$~cm
and the grounded-strap junction at $z=+4.54$~cm, downstream of the feed near
$z=0$. The same axial reflection is applied to the antenna, route and RF-sheath
map.}

{The curve samples the smoothed high-field map used for the white contours,
normalized to its maximum. Its largest value on the viewing-side helix is about
0.97, against 0.63 beneath the feed connection F (ratio 1.54). This
nonmonotonic amplitude need not follow the voltage along an antenna conductor:
it can reflect field concentration, the plasma response and inductive
electromagnetic effects. The calculation retains the total RF field and does not
separate capacitive and inductive excitation, so neither these maxima nor their
proximity to ground identify the heating mechanism.}

{As a numerical check, the saved finite-element solution was evaluated
directly at 1001 points on the route with the same field expression and dataset.
The model's sheath surface has radius 62.5~mm, {about 2~mm outside the 60.2-mm plasma-facing radius of the IR
reconstruction;} $z$ and $\theta$ are registered by radial projection. The
unsmoothed exported-grid profile has correlation 0.997 with the direct
evaluation and an RMS difference of 1.6\% of the route maximum; narrow minima
are sensitive to interpolation (largest pointwise difference 27\%). The
viewing-side maximum remains in the direct solution, near
$(z,\theta)=(-0.11~\mathrm{cm},269.6^\circ)$, with a maximum-to-feed ratio of
1.56, so it is not introduced by display smoothing. This check validates neither
an inductive/capacitive decomposition nor the experimental azimuthal
registration.}

\begin{acknowledgments}
We thank Dr. K. Fujii and Dr. R. Goulding for helpful discussions and valuable comments on the
manuscript. 

This work was supported by the U.S. Department of Energy under Contract
No.~DE-AC05-00OR22725. This research used resources of the ORNL Research
Cloud Infrastructure at Oak Ridge National Laboratory, supported by the
Office of Science of the U.S. Department of Energy under the same contract.
This manuscript has been authored by UT-Battelle, LLC, under Contract
No.~DE-AC05-00OR22725 with the U.S. Department of Energy. The United States
Government retains and the publisher, by accepting the article for
publication, acknowledges that the United States Government retains a
non-exclusive, paid-up, irrevocable, world-wide license to publish or
reproduce the published form of this manuscript, or allow others to do so,
for United States Government purposes. The Department of Energy will provide
public access to these results of federally sponsored research in accordance
with the DOE Public Access Plan (\url{http://energy.gov/downloads/doe-public-access-plan}).
\end{acknowledgments}

\section*{Author Declarations}
\subsection*{Conflict of Interest}
The authors have no conflicts to disclose.

\section*{Data Availability Statement}
The data that support the findings of this study are available from the
corresponding author upon reasonable request.

\bibliographystyle{aipnum4-2}
\bibliography{protompex}

\end{document}